\documentclass[aip,cha,reprint,twocolumn,superscriptaddress]{revtex4-2}

\usepackage{amsmath,amssymb,bm}
\usepackage{booktabs}
\usepackage{amsthm,enumitem}
\newtheorem{theorem}{Theorem}[section]
\newtheorem{proposition}[theorem]{Proposition}
\newtheorem{lemma}[theorem]{Lemma}
\newtheorem{corollary}[theorem]{Corollary}
\newtheorem{conjecture}[theorem]{Conjecture}
\theoremstyle{definition}
\newtheorem{definition}[theorem]{Definition}
\theoremstyle{remark}
\newtheorem{remark}[theorem]{Remark}

\usepackage{graphicx}

\graphicspath{{Figures/}{./}} 

\newcommand{\R}{\mathbb{R}}
\newcommand{\E}{\mathbb{E}}
\newcommand{\dd}{\mathrm{d}}
\newcommand{\snr}{\mathrm{snr}}
\newcommand{\mmse}{\mathrm{mmse}}
\newcommand{\KL}[2]{D_{\mathrm{KL}}\!\left(#1 \,\middle\|\, #2\right)}
\newcommand{\CF}{\mathcal{C}_F}
\newcommand{\code}{\mathcal{L}}
\usepackage{xcolor}
\usepackage[colorlinks=true,citecolor=blue,urlcolor=blue,linkcolor=blue]{hyperref}

\begin{document}

\title{A Generative Computational Calculus of Physical Complexity}

\author{Nima Dehghani}
\email{nima.dehghani@mit.edu}

\affiliation{McGovern Institute for Brain Research, Massachusetts Institute of Technology, Cambridge, MA 02139, USA}
\affiliation{The NSF AI Institute for Artificial Intelligence and Fundamental Interactions, Massachusetts Institute of Technology, Cambridge, MA 02139, USA}

\date{\today}

\begin{abstract}
Quantifying the complexity of empirical data remains fragmented across incompatible measures, while the deepest theoretical constructs---Kolmogorov complexity, logical depth, and effective complexity---are formally uncomputable. Here we invert the classical measurement program through non-equilibrium statistical mechanics: rather than applying a static estimator \emph{to} data, we ask how much dynamical work is required to \emph{assemble} the data from thermal equilibrium. We operationalize assembly via score-based diffusion, whose forward (data$\to$noise) Fokker--Planck relaxation and reverse (noise$\to$data) probability-flow transport form exact inverse arms, in analogy with differentiation and integration. From a single trained score network we extract coordinated readouts of randomness (an exact source-coding codelength), regularity (a scale-resolved mutual-information spectrum), and complexity (the excess Fisher information over the data's moment-matched Gaussian shadow). Under finite second moments, we prove that the canonical complexity functional $\CF$ obeys an endpoint-vanishing complexity criterion: it vanishes for point masses and Gaussian laws, and is strictly positive for all non-Gaussian laws (possibly infinite for singular distributions). We further establish that its integrand is the squared $L^2$ deviation of the score from affinity (equivalently, the squared excess reconstruction velocity over affine transport), and that its scale integral collapses to the negentropy $\KL{p_0}{g_0}$ while its scale-resolved density $c(\gamma)$ localizes structure across signal-to-noise ratio $\gamma$ and extracts manifold codimension from high-$\gamma$ scaling. Across a standardized mode-filling family, a learned score network reproduces the broad one-humped quadrature profile (Spearman $\rho_S = 0.98$), peaking at ${\sim}10\times$ an empirically calibrated noise floor and placing both the Gaussian control and the many-mode tail near the empirical noise floor. 
\setcounter{mpfootnote}{1}\footnote{Context \& Overview:\\ \url{https://neurovium.science/posts/pblog-GCC}}
\end{abstract}

\maketitle

\emph{Introduction.---}A central ambition of statistical physics and complexity science is to distinguish genuine structural organization from mere disorder~\cite{Grassberger1986,Crutchfield1989,Lloyd1988,Feldman1998,Bialek2001,Lloyd2001,Prokopenko2009,Crutchfield2012,Dehghani2025}. Yet the program faces two structural impasses. The first is \emph{fragmentation}: Shannon and block entropies, algorithmic compressibility, and dynamical predictability probe disparate facets of a system under incompatible coarse-grainings and estimator assumptions~\cite{Shannon1948,Kolmogorov1968,Grassberger1986,Crutchfield1989,Bialek2001}. The second is \emph{uncomputability}: Boltzmann--Shannon entropy and Kolmogorov complexity are monotone in randomness, conflating a structureless ideal gas with an intricately organized state; meanwhile, the canonical measures engineered to be \emph{one-humped}---vanishing at both perfect order and perfect randomness, such as Bennett's logical depth~\cite{Bennett1988} and Gell-Mann and Lloyd's effective complexity~\cite{Gellman1996}---are formally uncomputable~\cite{Kolmogorov1968,Bennett1988,Gellman1996,Feldman1998}. Practical analysis is thus forced back onto empirical proxies whose implicit priors and coarse-graining scales remain hidden inside estimator choices~\cite{Dehghani2025}.

In this Letter, we resolve both impasses by inverting the measurement paradigm. Instead of evaluating a static functional \emph{on} a dataset, we ask how hard the dataset is to \emph{produce} dynamically from structureless equilibrium, and we make production operational through the non-equilibrium statistical mechanics of score-based diffusion models~\cite{Shol2015,Ho2020,Song2021}. A diffusion model couples two conjugate processes: a forward Ornstein--Uhlenbeck (OU) relaxation that progressively dissolves data structure into isotropic Gaussian noise, and a reverse process that reconstructs the data by transporting noise along the marginal score field $\nabla_x \log p_t(x)$. Two foundational theorems guarantee that these processes are \emph{exact inverses}---in distribution via Anderson's time-reversal theorem~\cite{Anderson1982} and pointwise via the deterministic probability-flow ordinary differential equation (ODE)~\cite{Chen2018,Song2021}.

We treat dissolution and reconstruction not as mere generative utilities, but as the two inverse arms of a \emph{generative computational calculus}. Just as differentiation and integration generate an open-ended analytical toolkit through their compositions, the forward and reverse diffusion arms generate a coordinated family of complexity-theoretic functionals along the trajectory linking data and equilibrium---all evaluated from a single learned score network $s_\theta(x,t)$. Our main contributions are fourfold: (i) we define the canonical complexity functional $\CF$ as the integrated excess Fisher information of the diffusing marginals over their Gaussian shadow and prove, assuming only finite second moments, the endpoint-vanishing and strict non-Gaussian positivity properties underlying its one-humped phenomenology; (ii) we prove an $L^2(p_t)$ projection identity demonstrating that the complexity integrand is the squared residual of the score field against its best affine approximation---so that \emph{physical structure is the non-affinity of the score field}, and complexity is the excess kinetic work of the reconstruction flow; (iii) we establish a unification identity, $\CF = \KL{p_0}{g_0}$, that synthesizes classical information--estimation relations~\cite{Guo2005,Verdu2010,Kong2023} into a fundamental theorem whose \emph{scale-resolved density} $c(\gamma)$ localizes structure in resolution space and extracts intrinsic manifold codimension~\cite{Stanczuk2022,Stanczuk2024}; and (iv) we validate the calculus both analytically on a bimodal mixture and empirically with a learned score network across a mode-filling family.

\emph{The two inverse arms and canonical coarse-graining.---}Let the empirical data $x_0 \in \R^d$ follow a probability law $p_0$ satisfying only the minimal hypothesis of finite second moments, $\E_{p_0}[\|x_0\|^2] < \infty$, with mean $m_0$ and covariance $\Sigma_0$. The \emph{forward (dissolution) arm} $\mathcal{D}_{0\to t}$ evolves $x_t$ on $t \in [0,1]$ via the variance-preserving OU stochastic differential equation (SDE):
\begin{equation}
\dd x_t = -\tfrac{1}{2}\beta(t)\,x_t\,\dd t + \sqrt{\beta(t)}\,\dd W_t, \qquad x_0 \sim p_0,
\label{eq:fwd}
\end{equation}
where $\beta(t) > 0$ is the noise schedule and $W_t$ is a standard Wiener process in $\R^d$. Integrating Eq.~\eqref{eq:fwd} yields the closed-form Gaussian transition kernel $q(x_t \mid x_0) = \mathcal{N}(x_t;\, \alpha_t x_0,\, \sigma_t^2 I_d)$, or $x_t = \alpha_t x_0 + \sigma_t \varepsilon$ with $\varepsilon \sim \mathcal{N}(0, I_d)$ independent of $x_0$, where $\alpha_t = \exp(-\frac{1}{2}\int_0^t \beta(u)\,\dd u)$ and $\sigma_t^2 = 1 - \alpha_t^2$. The marginal density $p_t(x)$ obeys the Fokker--Planck PDE $\partial_t p_t = \frac{1}{2}\beta(t)\nabla\cdot(x p_t + \nabla p_t)$ and approaches the maximum-entropy reference measure $\mathcal{N}(0,I_d)$ as $\int_0^t\beta(u)\,\dd u \to \infty$ (equivalently, $\alpha_t\to 0$). For a finite noise schedule, the terminal marginal $p_1$ is only approximately Gaussian; the full-SNR identities below refer to the idealized complete-noising limit.

Rescaling $x_t$ by $\sigma_t$ reveals that every time slice is an additive Gaussian channel $y_\gamma := x_t/\sigma_t = \sqrt{\gamma}\,x_0 + \varepsilon$ indexed by the signal-to-noise ratio (SNR)
\begin{equation}
\gamma(t) := \snr(t) = \frac{\alpha_t^2}{\sigma_t^2}, \qquad \frac{\dd\gamma}{\dd t} = -\beta(t)\,\frac{\alpha_t^2}{\sigma_t^4}.
\label{eq:clock}
\end{equation}
Because any two schedules $\beta(t)$ passing through the same $\gamma$ induce the exact same marginal channel $x_0 \to y_\gamma$, $\gamma \in (0,\infty)$ is the natural, schedule-independent clock of the calculus: \emph{scale is signal-to-noise ratio}. This resolves a foundational dilemma of complexity theory---the arbitrariness of choosing a single coarse-graining map $\pi: \Omega_{\mathrm{micro}} \to \Omega_{\mathrm{macro}}$~\cite{Lloyd1988,Gellman1996}. Because the forward trajectory forms a Markov filtration ($x_0 \to x_t \to x_{t'}$ for $t < t'$), the data-processing inequality guarantees that mutual information decays monotonically, $I(x_0; x_{t'}) \le I(x_0; x_t)$. The forward arm thus replaces a single ad-hoc partition with a canonical one-parameter family of coarse-grainings $\{\pi_\gamma\}_{\gamma \in (0,\infty)}$ that sweeps continuously from microscopic precision ($\gamma \to \infty$) to macroscopic equilibrium ($\gamma \to 0$).

The \emph{reverse (reconstruction) arm} $\mathcal{R}_{1\to 0}$ is governed entirely by the marginal score field $s(x,t) := \nabla_x \log p_t(x)$, estimated from samples by training a neural network $s_\theta(x,t)$ via denoising score matching~\cite{Hyvarinen2005,Vincent2011}. Anderson's theorem~\cite{Anderson1982} guarantees that the reverse-time SDE $\dd x_t = [-\frac{1}{2}\beta(t)x_t - \beta(t)s(x_t,t)]\,\dd t + \sqrt{\beta(t)}\,\dd\bar{W}_t$ inverts $\mathcal{D}_{0\to 1}$ exactly in distribution ($\mathcal{R}_{1\to 0}\circ\mathcal{D}_{0\to 1} = \mathrm{id}$ on laws). Stronger still, rewriting the Fokker--Planck equation as the Liouville continuity equation $\partial_t p_t + \nabla\cdot(p_t v) = 0$ yields the deterministic probability-flow ODE~\cite{Song2021,Chen2018}:
\begin{equation}
\frac{\dd x_t}{\dd t} = v(x_t,t) := -\tfrac{1}{2}\beta(t)\big[x_t + s(x_t,t)\big].
\label{eq:pf}
\end{equation}
At positive, finite-noise times and under standard regularity and nonexplosion conditions, Eq.~\eqref{eq:pf} generates an invertible flow map $\Phi_{a\to b}: \R^d \to \R^d$ ($\Phi_{b\to a} = \Phi_{a\to b}^{-1}$) transporting $p_a$ to $p_b$. At singular or fully noised endpoints, such maps must instead be understood through appropriate limits. When $s$ is approximated by a learned network $s_\theta$, all functionals below are exact for the model law $p_\theta$ and estimate those of $p_0$, with approximation error depending on the learned score and the functional being evaluated~\cite{SM}. This model-relativity is a deliberate strength: whereas classical proxies conceal their assumptions inside bespoke estimators, here relativity enters at declared, auditable points (training ensemble, network class, schedule band, and baseline family).

\emph{Three coordinated axis functionals.---}From the single score field $s(x,t)$ we extract three coordinated readouts corresponding to the three axes of physical description: randomness, regularity, and complexity~\cite{Dehghani2025}.

First, \emph{randomness} is quantified by the exact per-sample codelength $\code(x_0) := -\log_2 p_\theta(x_0)/d$ in bits per dimension. Integrating the instantaneous change-of-variables rate $\frac{\dd}{\dd t}\log p_t(x_t) = -\nabla_x \cdot v(x_t,t)$ along $x_t = \Phi_{0\to t}(x_0)$ gives~\cite{Chen2018,Grathwohl2019}
\begin{equation}
-\log p_\theta(x_0) = -\log p_1\!\big(\Phi_{0\to 1}(x_0)\big) - \int_0^1 \nabla_x \cdot v(x_t,t)\,\dd t.
\label{eq:codelength}
\end{equation}
For an accurately specified model, $\E[\code(x_0)]$ estimates the differential-entropy-based coding rate in bits per dimension (up to the chosen quantization convention). Rather than distorting entropy to vanish at high disorder, the calculus preserves $\code$ as an exact, monotone disorder readout and pairs it with distinct regularity and complexity axes.

Second, \emph{regularity} is captured by the structure-decay spectrum $\rho(\gamma)$. By Tweedie's formula~\cite{Robbins1956,Efron2011}, the Bayes-optimal minimum mean-square error (MMSE) denoiser is a direct readout of the score, $\hat{x}_0(x_t,t) := \E[x_0 \mid x_t] = (x_t + \sigma_t^2 s(x_t,t))/\alpha_t$, with denoising error $\mmse_p(\gamma) := \E\|x_0 - \hat{x}_0(x_t,t)\|^2_{\snr=\gamma}$. Invoking the Guo--Shamai--Verd\'u I--MMSE theorem~\cite{Guo2005} on the Gaussian channel $y_\gamma = \sqrt{\gamma}\,x_0 + \varepsilon$ yields the exact identity
\begin{equation}
\rho(\gamma) := \frac{\dd}{\dd\gamma} I(x_0; x_t)\Big|_{\snr=\gamma} = \tfrac{1}{2}\,\mmse_p(\gamma).
\label{eq:rho}
\end{equation}
Equation~\eqref{eq:rho} provides a quantitative spectroscopy of structure: integrating $\rho(\gamma)$ over any interval $[\gamma_1, \gamma_2]$ counts the exact nats of mutual information resolved within that scale band.

Third, \emph{complexity} measures the nontrivial dynamical effort expended by the reverse arm to assemble $p_0$ beyond trivial affine rescaling. At each time $t$, let $g_t = \mathcal{N}(m_t, \Sigma_t)$ denote the moment-matched Gaussian shadow of $p_t$. Because the forward kernel is affine, $m_t = \alpha_t m_0$ and $\Sigma_t = \alpha_t^2 \Sigma_0 + \sigma_t^2 I_d$, which means the shadow operation commutes with diffusion: $g_t = \mathcal{D}_{0\to t}[g_0]$ is itself the exact time-$t$ diffusion trajectory of the data's Gaussian shadow $g_0 = \mathcal{N}(m_0, \Sigma_0)$. Letting $J(p) := \E_p\|\nabla\log p\|^2$ denote the Fisher information (so $J(g_t) = \operatorname{tr}\Sigma_t^{-1}$), we define the canonical \emph{excess Fisher complexity}:
\begin{equation}
\CF := \tfrac{1}{2}\int_0^1 \beta(t)\,\big[J(p_t) - J(g_t)\big]\,\dd t.
\label{eq:cf}
\end{equation}

\begin{figure*}[t]
\centering
\includegraphics[width=0.98\textwidth]{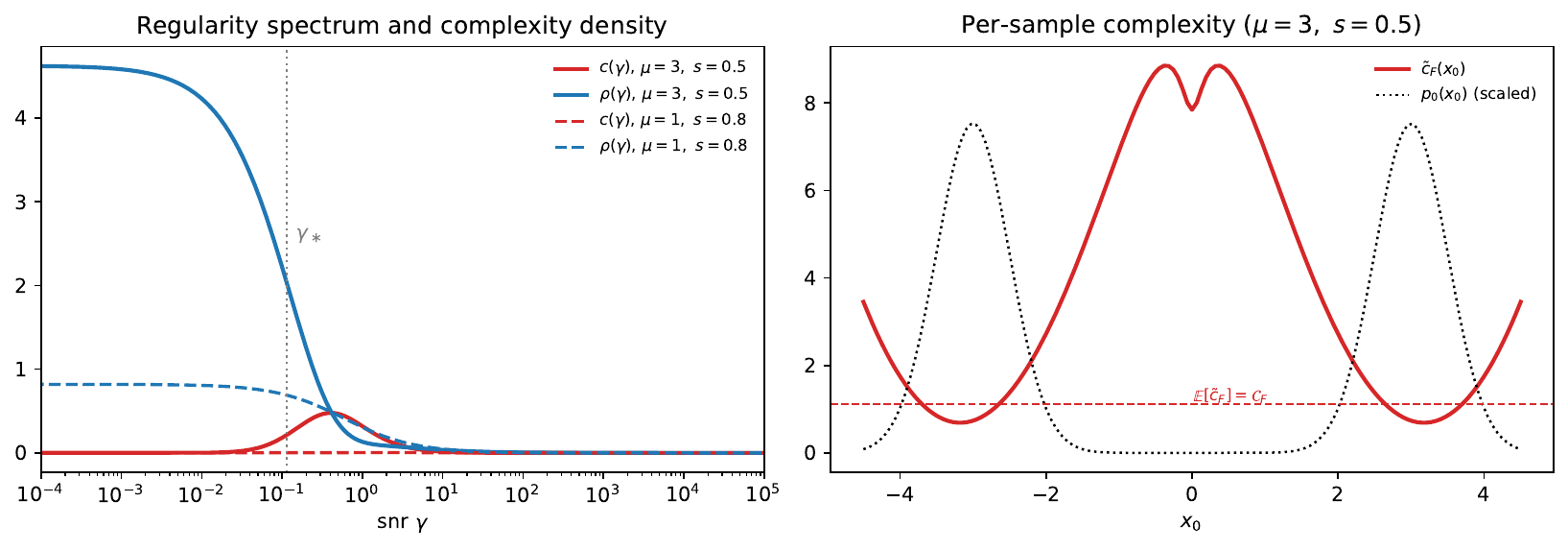}
\caption{\textbf{Exact-score demonstration on the symmetric Gaussian mixture} $p_0 = \frac{1}{2}\mathcal{N}(-\mu, s^2) + \frac{1}{2}\mathcal{N}(+\mu, s^2)$.
\emph{Left:} Regularity spectrum $\rho(\gamma)$ (blue) and complexity density $c(\gamma)$ (red) for well-separated ($\mu{=}3, s{=}0.5$, solid) and weakly separated ($\mu{=}1, s{=}0.8$, dashed) mixtures. The complexity density forms a localized bump rising through the mode-resolvability crossover $\gamma_\ast = 1/(\mu^2{-}s^2)$ (vertical dotted line); the weakly separated, nearly Gaussian mixture carries substantial regularity $\rho(\gamma)$ but negligible complexity $c(\gamma)$ at every scale, demonstrating clean separation of the axes. \emph{Right:} Nonnegative per-sample complexity $\tilde{c}_F(x_0)$ (solid red) overlaid on the scaled data density $p_0(x_0)$ (dotted black). Complexity is lowest at the mode centers $x_0 = \pm\mu$ (locally Gaussian neighborhoods) and highest in the contested inter-mode region and outer tails where the score departs maximally from affinity, with a symmetry dip at $x_0 = 0$ where $s(0,t)=0$; its $p_0$-average (horizontal dashed line) recovers $\CF$ to relative error $\le 10^{-8}$ (End Matter, Appendix~D).}
\label{fig:mixture}
\end{figure*}

Three structural lemmas (proved in End Matter, Appendix~A) anchor the theory and illuminate the physical meaning of $\CF$:
\begin{enumerate}
\item \emph{Gaussian smoothing lemma:} For any $p_0$ with finite second moments and any $t \in (0,1]$, $p_t$ is $C^\infty$-smooth and strictly positive everywhere, with $s(x,t) = -\sigma_t^{-1}\E[\varepsilon \mid x_t = x]$ and $J(p_t) \le d/\sigma_t^2 < \infty$. The forward diffusion instantaneously manufactures all required smoothness, eliminating any regularity assumptions on the raw data $p_0$.
\item \emph{Stam--Cram\'er--Rao inequality:} At every $t \in (0,1]$, $J(p_t) \ge \operatorname{tr}\Sigma_t^{-1} = J(g_t)$, with equality if and only if $p_t = g_t$ is Gaussian~\cite{Stam1959}.
\item \emph{Orthogonal projection identity:} In the Hilbert space $L^2(p_t)$, the Gaussian shadow score $s_{g_t}(x) = -\Sigma_t^{-1}(x - m_t)$ is the exact orthogonal projection of the true score $s(x,t)$ onto the subspace of affine vector fields. Consequently, writing the score residual as $\Delta s(x,t) := s(x,t) - s_{g_t}(x)$, the excess Fisher information is the expected squared residual norm:
\begin{equation}
J(p_t) - J(g_t) = \E_{p_t}\!\big\|s(x_t,t) - s_{g_t}(x_t)\big\|^2 = \E_{p_t}\!\big\|\Delta s(x_t,t)\big\|^2.
\label{eq:proj}
\end{equation}
\end{enumerate}

Equation~\eqref{eq:proj} unites three physical perspectives on complexity. Statistically, structure in this calculus is precisely the \emph{non-affinity of the score field}. Geometrically, because a Gaussian shadow has an affine score, its probability-flow velocity $v_g(x,t) = -\frac{1}{2}\beta(t)[x + s_{g_t}(x)]$ generates trivial affine transport; by Eq.~\eqref{eq:pf}, $v(x,t) - v_g(x,t) = -\frac{1}{2}\beta(t)\Delta s(x,t)$, so $\CF = \int_0^1 \frac{2}{\beta(t)}\E_{p_t}\|v - v_g\|^2\,\dd t$ is the integrated excess kinetic effort of the reconstruction flow---an operational realization of Bennett's logical depth~\cite{Bennett1988}. Thermodynamically, via the OU de Bruijn relation $\frac{\dd}{\dd t}[h(p_t) - h(g_t)] = \frac{1}{2}\beta(t)[J(p_t) - J(g_t)]$, $\CF$ equals the excess irreversible entropy production required to dissolve the data's structure relative to its Gaussian shadow, furnishing a computable surrogate for Lloyd and Pagels's thermodynamic depth~\cite{Lloyd1988}. Moreover, $\CF$ is strictly invariant under invertible affine transformations $x_0 \mapsto A x_0 + b$, ensuring that complexity reflects structural geometry rather than coordinate scaling.

\emph{Endpoint-vanishing complexity criterion.---}Assuming only $\E_{p_0}[\|x_0\|^2] < \infty$, $\CF$ satisfies the following endpoint and positivity properties (proof in End Matter, Appendix~A):
(i) \emph{Perfect order:} If $x_0 = c$ almost surely ($p_0 = \delta_c$), then $p_t = \mathcal{N}(\alpha_t c, \sigma_t^2 I_d)$ is an exact isotropic Gaussian for every $t \in (0,1]$, so $\Delta s \equiv 0$ and $\CF = 0$.
(ii) \emph{Perfect randomness:} If $p_0 = \mathcal{N}(m_0, \Sigma_0)$ is any Gaussian---including the maximum-entropy equilibrium $\mathcal{N}(0, I_d)$ as well as degenerate lower-dimensional Gaussians---then $p_t = g_t$ for all $t \in (0,1]$ and $\CF = 0$.
(iii) \emph{Strict positivity for all non-Gaussian structure:} $\CF \ge 0$ always, and $\CF > 0$ strictly whenever $p_0$ is non-Gaussian.
These properties provide the mathematical foundation for the characteristic \emph{one-humped phenomenology} of complexity: it vanishes at the extremes of perfect order and Gaussian randomness and is positive for intermediate non-Gaussian structure, without requiring a unique maximum along every interpolation. The strictness proof hinges on a remarkable property of the OU channel: if $p_t$ were Gaussian at any interior time $t \in (0,1)$ (where $\alpha_t, \sigma_t > 0$), then for every direction $u \in \R^d$, the projection $\langle u, x_t\rangle = \alpha_t\langle u, x_0\rangle + \sigma_t\langle u, \varepsilon\rangle$ would be a univariate Gaussian expressible as the sum of two independent random variables, the second of which is Gaussian. By Cram\'er's decomposition theorem~\cite{Cramer1936}, $\langle u, x_0\rangle$ must be Gaussian for every $u \in \R^d$, which by Fourier inversion of the characteristic function $\varphi_{x_0}(u) = \E[e^{i\langle u, x_0\rangle}]$ forces $p_0$ itself to be multivariate Gaussian. Thus any non-Gaussian structure in $p_0$ creates a strictly positive score residual $\E_{p_t}\|\Delta s\|^2 > 0$ at \emph{every} interior scale $t \in (0,1)$.

\emph{The unification identity and scale-resolved density.---}Connecting Fisher information to denoising error via Tweedie's identity yields the exact MMSE--Fisher relation $\mmse_p(t) = (\sigma_t^2/\alpha_t^2)[d - \sigma_t^2 J(p_t)]$ (End Matter, Appendix~A). Applying this relation to both $p_t$ and $g_t$ and changing the integration variable from $t$ to $\gamma(t)$ via Eq.~\eqref{eq:clock} collapses Eq.~\eqref{eq:cf} into a schedule-free integral over all scales:
\begin{equation}
\begin{aligned}
\CF &= \tfrac{1}{2}\int_0^\infty \!\big[\mmse_g(\gamma) - \mmse_p(\gamma)\big]\,\dd\gamma \\
&= \KL{p_0}{g_0}.
\end{aligned}
\label{eq:unif}
\end{equation}

When $p_0$ has a nonsingular covariance and finite differential entropy, this relative entropy also equals $h(g_0)-h(p_0)$; the entropy-difference expression is not defined for point masses or other singular laws. Equation~\eqref{eq:unif} establishes that $\CF$ equals the integrated \emph{denoising advantage} that structure confers over a Gaussian prior of matched covariance, and that this trajectory integral evaluates in closed form to the classical negentropy $\KL{p_0}{g_0}$~\cite{Comon1994,Guo2005,Verdu2010,Kong2023}.

In the full-noising limit, this identity plays the role of a fundamental theorem of calculus ($\int_a^b f'(x)\,\dd x = f(b) - f(a)$) or a fluctuation--dissipation relation: integrating local dynamical effort along the trajectory recovers an exact state function of the endpoints. Simultaneously, it clarifies why a single static scalar cannot be the final deliverable of complexity science, and directs attention to four genuinely new objects that have no static closed form:
(1) The \emph{scale-resolved complexity density} $c(\gamma) := \frac{1}{2}[\mmse_g(\gamma) - \mmse_p(\gamma)] = \rho_g(\gamma) - \rho_p(\gamma) \ge 0$, whose band integral $\CF[\gamma_{\min}, \gamma_{\max}] = \int_{\gamma_{\min}}^{\gamma_{\max}} c(\gamma)\,\dd\gamma$ localizes where structure resides along the resolution axis.
(2) \emph{Manifold codimension extraction:} When $p_0$ has a sufficiently regular density on a smooth $d_{\mathrm{int}}$-dimensional submanifold ($d_{\mathrm{int}} < d$), the static negentropy $\KL{p_0}{g_0} = \infty$ diverges and becomes unusable. In the calculus, however, $\mmse_g(\gamma) \sim d/\gamma$ while tangent--normal decomposition yields $\mmse_p(\gamma) \sim d_{\mathrm{int}}/\gamma$ at high SNR, so $c(\gamma) \sim (d - d_{\mathrm{int}})/(2\gamma)$ and
\begin{equation}
\CF[\gamma_{\min}, \gamma_{\max}] = \frac{d - d_{\mathrm{int}}}{2}\,\log\gamma_{\max} + O(1) \quad (\gamma_{\max} \to \infty).
\label{eq:codim}
\end{equation}

The asymptotic log-slope of band-limited complexity \emph{is} half the manifold codimension~\cite{Stanczuk2022,Stanczuk2024}, cleanly separating dimensionality reduction (the divergent log-slope) from on-manifold structural organization (the finite intercept).
(3) \emph{Per-sample complexity fields:} As detailed in End Matter (Appendix~B), $\CF$ decomposes across individual samples $x_0$ in two complementary ways: a signed compression view $c_{\mathrm{KL}}(x_0) = \log[p_0(x_0)/g_0(x_0)]$ (compression gain) and a strictly nonnegative field view $\tilde{c}_F(x_0) := \frac{1}{2}\int_0^1 \beta(t)\,\E_{x_t\mid x_0}\|\Delta s(x_t,t)\|^2\,\dd t = \int_0^1 \frac{2}{\beta(t)}\E_{x_t\mid x_0}\|v - v_g\|^2\,\dd t \ge 0$, which measures the excess reconstruction work integrated over the sample's forward noising cone and identifies where structure is locally contested.
(4) \emph{The Pythagorean baseline hierarchy:} If one wishes to count second-order correlations as structure, replacing the full-covariance shadow $g^{(1)} = \mathcal{N}(m_0, \Sigma_0)$ with the isotropic baseline $g^{(0)} = \mathcal{N}(m_0, \tau^2 I_d)$ ($\tau^2 = \operatorname{tr}\Sigma_0/d$) yields the exact orthogonal split $\KL{p_0}{g^{(0)}} = \CF + \frac{1}{2}[d\log\tau^2 - \log\det\Sigma_0]$ (End Matter, Appendix~C), separating higher-order non-Gaussian complexity from second-order correlation structure scale by scale.

\begin{figure}[t]
\centering
\includegraphics[width=0.95\columnwidth]{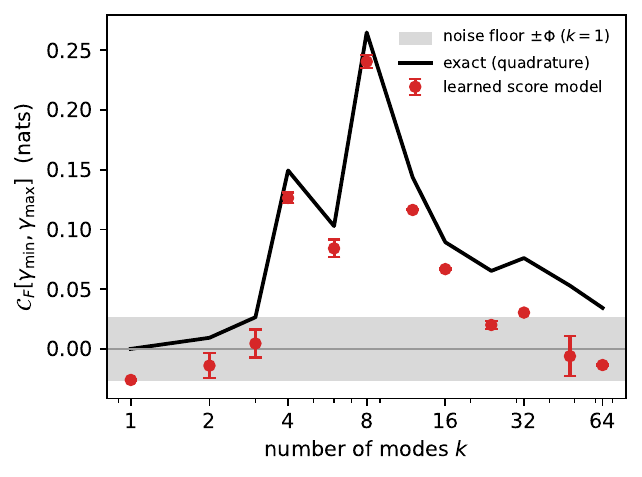}
\caption{\textbf{Intermediate-complexity structure captured by a learned score network.} Band-limited complexity $\CF[\gamma_{\min}, \gamma_{\max}]$ across the standardized mode-filling family of $k$ Gaussian modes (means drawn from a fixed $\mathcal{N}(0,1)$ pool, nested across $k$; raw component s.d.\ $0.15$; standardized to zero mean and unit variance), running from a single-Gaussian baseline ($k{=}1$) through multimodal structure ($4 \le k \le 32$) toward an approximately Gaussian many-mode regime (Gaussian in the limit $k\to\infty$ for an expanding i.i.d. pool). Black curve: exact quadrature. Red markers: learned MLP score model (mean $\pm$ s.d.\ over 2--3 seeds). Gray band: empirical noise floor $\pm\Phi$ ($\Phi = 0.026$ nats), defined by running the identical training pipeline on pure Gaussian data ($k{=}1$). The learned readout captures the broad intermediate peak and its realization-specific secondary structure (Spearman $\rho_S = 0.98$), rises to ${\sim}10\Phi$ at $k=8$, and returns both trivial endpoints inside the noise floor.}
\label{fig:hump}
\end{figure}

\emph{Analytical and learned demonstrations.---}Figure~\ref{fig:mixture} illustrates the calculus with exact scores on the symmetric bimodal mixture $p_0 = \frac{1}{2}\mathcal{N}(-\mu, s^2) + \frac{1}{2}\mathcal{N}(+\mu, s^2)$ in $d=1$. As derived in End Matter (Appendix~D), $\mmse_p(t)$ splits exactly into a single-mode Gaussian estimation error plus a mode-identification penalty proportional to $\E_{p_t}[\operatorname{sech}^2(m_t x/v_t)]$, which equals the posterior Bernoulli variance $\mathrm{Var}(Z \mid x_t=x)$ of the latent mode label $Z \in \{-1, +1\}$. Consequently, $c(\gamma)$ localizes around the mode-resolvability crossover $\gamma_\ast = 1/(\mu^2 - s^2)$ where the denoiser resolves the bimodal split, and decays as $\gamma^{-2}$ at high SNR (reflecting zero codimension, $d_{\mathrm{int}} = d = 1$). Comparing the well-separated ($\mu=3, s=0.5$) and weakly separated ($\mu=1, s=0.8$) mixtures demonstrates clean axis separation: the weakly separated law retains substantial regularity $\rho(\gamma)$ while its complexity density $c(\gamma)$ nearly vanishes across all scales. Meanwhile, the per-sample profile $\tilde{c}_F(x_0)$ (Fig.~\ref{fig:mixture}, right) reveals spatial phenomenology invisible to any ensemble scalar: complexity is minimal at the mode centers $x_0 = \pm\mu$ (where the law is locally Gaussian) and maximal in the contested inter-mode boundary and outer tails.

Figure~\ref{fig:hump} puts the full learning pipeline to the test across a standardized $k$-component mode-filling family (twelve values of $k$ from $1$ to $64$; unit variance $\Sigma_0 = 1$ so $\mmse_g(\gamma) = 1/(1+\gamma)$ identically). Because $\CF$ is affine-invariant and variance is fixed, order cannot be mimicked by shrinking amplitude: $k=1$ is a single Gaussian ($\CF = 0$), intermediate $k$ exhibits rich multimodal structure, and in the limit $k\to\infty$ over an expanding i.i.d. pool of Gaussian mode means, the standardized mixture re-Gaussianizes ($\CF \to 0$). The $k=1$ control tests a Gaussian baseline rather than a point-mass order limit. For each $k$, a 3-layer MLP denoiser $\hat{\varepsilon}_\theta(x_t, \gamma)$ is trained solely on samples via denoising score matching. By the Pythagorean theorem for conditional expectation, any suboptimal denoiser inflates $\mmse_p^{\mathrm{learned}}(\gamma) = \mmse_p^{\mathrm{exact}}(\gamma) + \E\|\hat{x}_0^{\mathrm{exact}} - \hat{x}_0^\theta\|^2$, biasing $\CF^{\mathrm{learned}}$ strictly downward (End Matter, Appendix~D)---meaning learning error can never hallucinate excess complexity upward. Calibrating the pipeline on pure Gaussian data ($k=1$) establishes the empirical noise floor $\Phi = 0.026$ nats. Across the entire family, the learned model tracks the exact quadrature curve---including its realization-specific peaks at $k=4, 8, 32$---with Spearman rank correlation $\rho_S = 0.979$, rising to ${\sim}10\Phi$ at $k=8$ while placing both trivial regimes ($k \le 3$ and $k \ge 48$) inside the noise floor.

\emph{Discussion.---}Viewing forward dissolution and reverse reconstruction as the two inverse arms of a computational calculus unifies statistical, algorithmic, and thermodynamic notions of complexity within a single trainable architecture~\cite{Dehghani2025,Lloyd2001,Prokopenko2009}. Beyond the canonical readouts $(\code, \rho, \CF)$, compositions of the arms yield derived operators that extend the scalar readouts: band-limited complexity integrals $\CF[\gamma_1, \gamma_2]$, nonlinear scale-space roundtrip projectors $\Pi_t = \mathcal{R}_{t\to 0}\circ\mathcal{D}_{0\to t}$ probing feature persistence, and cross-model transport maps $T_{A\to B} = \Phi^{(B)}_{1\to 0}\circ\Phi^{(A)}_{0\to 1}$ that provide a relative transport diagnostic through a shared approximately Gaussian reference frame, without claiming equivalence to algorithmic conditional complexity $K(A \mid B)$~\cite{SM}. The unification identity also clarifies what is, and what is not, new about the complexity functional. Its fully integrated value is the classical negentropy~\cite{Comon1994}, not an independent measure of complexity. What the dynamical construction adds is a resolution of this state function into contributions along a canonical coarse-graining trajectory. Two distributions with the same negentropy can have different complexity spectra, because their departure from affine reconstruction can occur at different scales. The natural analogue of a spectrum per logarithmic interval is $\gamma c(\gamma)$, whose integral over $\log\gamma$ gives the total complexity. This suggests a form of complexity spectroscopy in which the location and distribution of structural contributions, rather than their total magnitude alone, distinguish physical systems.

A second implication concerns the separation of structure from randomness~\cite{Feldman1998,Crutchfield2012,Dehghani2025}. The Gaussian shadow removes the reconstruction effort attributable to first and second moments, leaving the nonlinear component of the score. Thus a highly correlated Gaussian field can possess substantial regularity while having zero canonical complexity. This is not a claim that such a field lacks physical organization; it identifies precisely which organization is assigned to the reference model. The baseline hierarchy makes this distinction explicit by restoring second-order structure as a separate contribution. Likewise, the high-SNR codimension signature~\cite{Stanczuk2022,Stanczuk2024} illustrates how a divergent scalar complexity can carry useful geometric information when resolved in scale, rather than being discarded as an ill-defined statistic.

The framework also separates the definition of structure from the practical ability to resolve it. Finite noise bands restrict the accessible scales, and imperfect learned denoisers systematically reduce the population complexity estimate. The Gaussian calibration in Fig.~\ref{fig:hump} provides an empirical reference for this limitation, rather than a universal statistical significance threshold. Testing convergence across model capacities, sample sizes, and SNR bands will be important in applications where the relevant structure is weak or high-dimensional. The resulting program is not to replace uncomputable algorithmic notions~\cite{Kolmogorov1968,Bennett1988,Gellman1996} by an equivalent computable scalar, but to provide a physically motivated, operational set of complementary diagnostics. Because score-based generative modeling provides a general framework for learning data distributions~\cite{Shol2015,Ho2020,Song2021}, the same generative machinery used to reconstruct observations can in principle serve as an instrument for measuring how their structure is distributed across scales.


\section*{End Matter}

\emph{Appendix A: Proofs of the Structural Lemmas, Endpoint Criterion, and Unification Identity.---}%
\emph{1.~Smoothing Lemma.} For any $p_0$ with $\E\|x_0\|^2 < \infty$ and any $t \in (0,1]$, $\sigma_t^2 > 0$ so the convolution $p_t(x) = \int \mathcal{N}(x;\, \alpha_t x_0, \sigma_t^2 I_d)\,p_0(\dd x_0)$ is $C^\infty$-smooth and strictly positive on $\R^d$. Differentiating under the integral sign gives $\nabla_x p_t(x) = -\sigma_t^{-2}\int (x - \alpha_t x_0)\,\mathcal{N}(x;\,\alpha_t x_0, \sigma_t^2 I_d)\,p_0(\dd x_0)$. Dividing by $p_t(x)$ converts the integrand weight into the posterior $p(\dd x_0 \mid x_t = x)$, yielding $s(x,t) = -\sigma_t^{-1}\E[\varepsilon \mid x_t = x]$ where $\varepsilon = (x_t - \alpha_t x_0)/\sigma_t \sim \mathcal{N}(0, I_d)$, and rearranging gives Tweedie's formula $\E[x_0 \mid x_t] = (x_t + \sigma_t^2 s(x_t,t))/\alpha_t$~\cite{Robbins1956,Efron2011}. By conditional Jensen contraction, $J(p_t) = \sigma_t^{-2}\E\|\E[\varepsilon \mid x_t]\|^2 \le \sigma_t^{-2}\E\|\varepsilon\|^2 = d/\sigma_t^2 < \infty$. This guarantees finiteness and continuity of $J(p_t)$ on $(0,1)$ and justifies integration by parts at every $t > 0$.

\emph{2.~Stam Inequality and $L^2(p_t)$ Projection Identity.} For any smooth density $p$ with mean $m$, nonsingular covariance $\Sigma$, and score $u = \nabla\log p$, integration by parts gives $\E_p[u] = \int \nabla p\,\dd x = 0$ and the score--moment identity $\E_p[u(x)(x-m)^\top] = \int (\nabla p)(x-m)^\top\dd x = -I_d$. To project $u$ onto the affine family $\{b + A(x-m)\}$ in $L^2(p)$, we minimize $\E_p\|u - b - A(x-m)\|^2$: the normal equations yield $b = \E_p[u] = 0$ and $A\Sigma = \E_p[u(x-m)^\top] = -I_d$, so $A = -\Sigma^{-1}$ and the optimal affine score is precisely the Gaussian shadow score $s_g(x) = -\Sigma^{-1}(x-m)$. Expanding the squared residual and applying the score--moment identity twice gives $\E_p\|s_g\|^2 = \operatorname{tr}(\Sigma^{-2}\Sigma) = \operatorname{tr}\Sigma^{-1} = J(g)$ and $\E_p[u^\top s_g] = -\operatorname{tr}(\Sigma^{-1}\E_p[(x-m)u^\top]) = \operatorname{tr}\Sigma^{-1} = J(g)$, whence
\begin{equation}
\E_p\|u - s_g\|^2 = J(p) - 2J(g) + J(g) = J(p) - J(g) \ge 0,
\label{eq:em_proj}
\end{equation}
proving both Eq.~\eqref{eq:proj} and Stam's inequality $J(p) \ge \operatorname{tr}\Sigma^{-1}$ with equality iff $u = s_g$ a.e.\ ($p = g$)~\cite{Stam1959}.

\emph{3.~Endpoint-Vanishing Theorem.} (i) If $p_0 = \delta_c$, then $p_t = \mathcal{N}(\alpha_t c, \sigma_t^2 I_d) = g_t$ for all $t \in (0,1]$, so $J(p_t) - J(g_t) = 0$ on $(0,1]$ and $\CF = 0$. (ii) If $p_0 = \mathcal{N}(m_0, \Sigma_0)$ with $\Sigma_0 \succeq 0$, linearity of $x_t = \alpha_t x_0 + \sigma_t \varepsilon$ yields $p_t = \mathcal{N}(\alpha_t m_0, \alpha_t^2\Sigma_0 + \sigma_t^2 I_d) = g_t$ (nondegenerate for all $t > 0$), so $\CF = 0$. (iii) Nonnegativity follows from Eq.~\eqref{eq:em_proj}. For strict positivity, suppose $p_0$ is non-Gaussian and fix any $t \in (0,1)$, so $\alpha_t > 0$ and $\sigma_t > 0$. If $p_t$ were Gaussian, then for every $u \in \R^d$, the scalar projection $\langle u, x_t\rangle = \alpha_t\langle u, x_0\rangle + \sigma_t\langle u, \varepsilon\rangle$ would be univariate Gaussian and equal to the sum of two independent random variables with $\sigma_t\langle u, \varepsilon\rangle$ Gaussian. By Cram\'er's theorem~\cite{Cramer1936}, $\alpha_t\langle u, x_0\rangle$---and, dividing by $\alpha_t > 0$, $\langle u, x_0\rangle$---must be Gaussian with mean $u^\top m_0$ and variance $u^\top\Sigma_0 u$ for every $u \in \R^d$. The characteristic function of $x_0$ is therefore $\varphi_{x_0}(u) = \E[e^{i\langle u, x_0\rangle}] = \exp(i u^\top m_0 - \frac{1}{2}u^\top\Sigma_0 u)$ for all $u \in \R^d$, which by Fourier uniqueness forces $x_0 \sim \mathcal{N}(m_0, \Sigma_0)$, a contradiction. Thus $J(p_t) - J(g_t) > 0$ at every $t \in (0,1)$, and continuity implies $\CF > 0$.

\emph{4.~MMSE--Fisher Relation and Unification Identity.} Using Tweedie's formula, $\hat{x}_0(x_t,t) - x_0 = (\sigma_t/\alpha_t)(\varepsilon + \sigma_t s(x_t,t))$. Squaring and taking expectations with $\E[\varepsilon \mid x_t] = -\sigma_t s(x_t,t)$ gives $\E[\varepsilon^\top s(x_t,t)] = -\sigma_t J(p_t)$ and thus
\begin{equation}
\begin{aligned}
\mmse_p(t) &= \frac{\sigma_t^2}{\alpha_t^2}\big(d - 2\sigma_t^2 J(p_t) + \sigma_t^2 J(p_t)\big) \\
&= \frac{\sigma_t^2}{\alpha_t^2}\big(d - \sigma_t^2 J(p_t)\big).
\end{aligned}
\label{eq:em_mmse_fisher}
\end{equation}
Because $g_t = \mathcal{D}_{0\to t}[g_0]$ is the exact diffusion of $g_0$, Eq.~\eqref{eq:em_mmse_fisher} holds identically for $g_t$. Subtracting yields $J(p_t) - J(g_t) = (\alpha_t^2/\sigma_t^4)[\mmse_g(t) - \mmse_p(t)]$. Substituting Eq.~\eqref{eq:clock} ($\frac{1}{2}\beta(t)(\alpha_t^2/\sigma_t^4)\,\dd t = -\frac{1}{2}\,\dd\gamma$) transforms Eq.~\eqref{eq:cf} into $\CF = \frac{1}{2}\int_0^\infty [\mmse_g(\gamma) - \mmse_p(\gamma)]\,\dd\gamma$. By I--MMSE~\cite{Guo2005}, the integral up to cutoff $\Gamma$ is $I_g(\Gamma) - I_p(\Gamma) = [h(\sqrt{\Gamma}g_0 + \varepsilon) - h(\varepsilon)] - [h(\sqrt{\Gamma}x_0 + \varepsilon) - h(\varepsilon)]$. For any finite $\Gamma$, the channel outputs of $p_0$ and $g_0$ have matching first and second moments, hence $I_g(\Gamma)-I_p(\Gamma)=\KL{p_{y_\Gamma}}{g_{y_\Gamma}}$. Rescaling the outputs by $1/\sqrt{\Gamma}$ identifies both laws with Gaussian convolutions of $p_0$ and $g_0$ at vanishing variance. Data processing and lower semicontinuity of relative entropy then give $\KL{p_{y_\Gamma}}{g_{y_\Gamma}}\to\KL{p_0}{g_0}$, including the extended value $+\infty$ for singular non-Gaussian laws. For nonsingular finite-entropy densities, the limit also equals $h(g_0)-h(p_0)$.

\emph{Appendix B: Per-Sample Complexity Fields, Flow Effort, and Manifold Codimension.---}%
The ensemble complexity $\CF$ admits two exact per-sample decompositions averaging to $\CF = \E_{p_0}[c_{\mathrm{KL}}(x_0)] = \E_{p_0}[\tilde{c}_F(x_0)]$:
\begin{align}
c_{\mathrm{KL}}(x_0) &:= \log p_0(x_0) - \log g_0(x_0) \nonumber\\
&\phantom{:} = d\ln 2\,\big[\code_g(x_0) - \code_p(x_0)\big], \label{eq:em_ckl}\\
\tilde{c}_F(x_0) &:= \tfrac{1}{2}\int_0^1 \beta(t)\,\E_{x_t\sim q(\cdot\mid x_0)}\!\big\|\Delta s(x_t,t)\big\|^2\,\dd t \nonumber\\
&= \int_0^1 \frac{2}{\beta(t)}\,\E_{x_t\sim q(\cdot\mid x_0)}\!\big\|(v - v_g)(x_t,t) \big\|^2\,\dd t \ge 0. \label{eq:em_ctilde}
\end{align}

Here $c_{\mathrm{KL}}(x_0)$ is the signed compression gain (in nats) of encoding $x_0$ with the structured flow~\eqref{eq:codelength} rather than the Gaussian shadow code, whereas $\tilde{c}_F(x_0)$ is strictly nonnegative and measures the integrated squared excess velocity $v - v_g = -\frac{1}{2}\beta(t)\Delta s$ of the reconstruction flow over affine transport along the sample's forward noising cone $q(x_t \mid x_0)$ (using $\beta\,\dd t = -\dd\gamma/[\gamma(1+\gamma)]$ in the $\gamma$-clock).

When $p_0$ is supported on a smooth $d_{\mathrm{int}}$-dimensional submanifold $\mathcal{M} \subset \R^d$ ($d_{\mathrm{int}} < d$) with nondegenerate ambient covariance $\Sigma_0 \succ 0$ (eigenvalues $\lambda_i > 0$), $\mmse_g(\gamma) = \sum_{i=1}^d \lambda_i/(1+\gamma\lambda_i) = d/\gamma - \operatorname{tr}(\Sigma_0^{-1})/\gamma^2 + O(\gamma^{-3})$ as $\gamma \to \infty$. At any $x_0 \in \mathcal{M}$, splitting $\R^d = T_{x_0}\mathcal{M} \oplus N_{x_0}\mathcal{M}$ decomposes the noise into tangent ($\E\|\varepsilon_\parallel\|^2 = d_{\mathrm{int}}$) and normal ($\E\|\varepsilon_\perp\|^2 = d - d_{\mathrm{int}}$) components. For $\gamma \gg 1$, the optimal denoiser projects out normal fluctuations up to manifold curvature while retaining tangent uncertainty, yielding $\mmse_p(\gamma) = d_{\mathrm{int}}/\gamma + O(\gamma^{-2})$. Thus $c(\gamma) = (d - d_{\mathrm{int}})/(2\gamma) + O(\gamma^{-2})$, giving Eq.~\eqref{eq:codim}.

\emph{Appendix C: The Pythagorean Baseline Hierarchy.---}%
Let $\mathcal{G}_0 = \{\mathcal{N}(m, \tau^2 I_d)\} \subset \mathcal{G}_1 = \{\mathcal{N}(m, \Sigma)\}$ denote nested isotropic and full-covariance Gaussian baseline families, with moment-matched projections $g^{(0)} = \mathcal{N}(m_0, \tau^2 I_d)$ ($\tau^2 = \operatorname{tr}\Sigma_0/d$) and $g^{(1)} = \mathcal{N}(m_0, \Sigma_0) = g_0$. Because $\log[g^{(1)}(x)/g^{(0)}(x)]$ is quadratic in $x$ and $p_0, g^{(1)}$ share identical first and second moments, $\E_{p_0}[\log(g^{(1)}/g^{(0)})] = \KL{g^{(1)}}{g^{(0)}}$, yielding the exact Pythagorean decomposition:
\begin{equation}
\begin{aligned}
\underbrace{\KL{p_0}{g^{(0)}}}_{\text{total structure}} &= \underbrace{\KL{p_0}{g^{(1)}}}_{\text{non-Gaussian } (\CF)} \\
&\quad + \underbrace{\tfrac{1}{2}\big[d\log\tau^2 - \log\det\Sigma_0\big]}_{\text{correlation structure } \KL{g^{(1)}}{g^{(0)}} \ge 0},
\end{aligned}
\label{eq:em_pythag}
\end{equation}
with scale-resolved correlation density $c_{\mathrm{corr}}(\gamma) = \frac{1}{2}[\mmse_{g^{(0)}}(\gamma) - \mmse_{g^{(1)}}(\gamma)] = \frac{1}{2}\sum_{i=1}^d [\tau^2/(1+\gamma\tau^2) - \lambda_i/(1+\gamma\lambda_i)] \ge 0$.

\emph{Appendix D: Analytical Mixture Worksheet and Learned-Model Protocol.---}%
For $p_0(x_0) = \frac{1}{2}\mathcal{N}(-\mu, s^2) + \frac{1}{2}\mathcal{N}(+\mu, s^2)$ in $d=1$ ($\Sigma_0 = \mu^2 + s^2$): $p_t$ is the symmetric mixture with $m_t = \alpha_t\mu$, $v_t = \alpha_t^2 s^2 + \sigma_t^2$, $\Sigma_t = v_t + m_t^2$, score $s(x,t) = -x/v_t + (m_t/v_t)\tanh(m_t x/v_t)$, score residual $\Delta s(x,t) = -x m_t^2/(v_t\Sigma_t) + (m_t/v_t)\tanh(m_t x/v_t)$, and Fisher information $J(p_t) = 1/v_t - (m_t^2/v_t^2)\E_{p_t}[\operatorname{sech}^2(m_t x/v_t)]$. Substituting $J(p_t)$ into Eq.~\eqref{eq:em_mmse_fisher} yields the exact decomposition
\begin{equation}
\mmse_p(t) = \underbrace{\frac{\sigma_t^2 s^2}{v_t}}_{\text{within-mode}} + \underbrace{\frac{\sigma_t^4 \mu^2}{v_t^2}\,\E_{p_t}\!\big[\operatorname{sech}^2(m_t x/v_t)\big]}_{\text{mode-identification error}},
\label{eq:em_mix_mmse}
\end{equation}
where $\operatorname{sech}^2(m_t x/v_t) = 4p(Z{=}{+}1\mid x)p(Z{=}{-}1\mid x) = \mathrm{Var}(Z \mid x_t=x)$ is the posterior variance of the binary mode label $Z \in \{-1, +1\}$. In the $\gamma$-clock, the mode-resolvability ratio $\kappa(\gamma) = m_t^2/v_t = \mu^2\gamma/(1 + s^2\gamma)$ crosses unity at $\gamma_\ast = 1/(\mu^2 - s^2)$ ($\mu > s$), and at high SNR ($\gamma \to \infty$) the $1/\gamma$ terms in $\mmse_g(\gamma) = \Sigma_0/(1+\gamma\Sigma_0)$ and $\mmse_p(\gamma)$ cancel, leaving $c(\gamma) \simeq \mu^2/[2s^2(s^2+\mu^2)]\,\gamma^{-2}$. Numerical quadrature and Monte Carlo confirm Eq.~\eqref{eq:unif} ($\CF = 1.112312$ for $\mu{=}3, s{=}0.5$; $\CF = 0.028797$ for $\mu{=}1, s{=}0.8$) and Eq.~\eqref{eq:em_proj} to relative error $\le 2\times 10^{-8}$~\cite{SM}.

In Fig.~\ref{fig:hump}, 64 raw mode centers $\{m_i\}_{i=1}^{64} \stackrel{\mathrm{i.i.d.}}{\sim} \mathcal{N}(0,1)$ are drawn once with raw component s.d.\ $s_{\mathrm{raw}} = 0.15$; for each $k$, the $k$-component mixture is standardized by its exact mean $\bar{m}_k$ and variance $V_k = s_{\mathrm{raw}}^2 + \frac{1}{k}\sum_{i=1}^k (m_i - \bar{m}_k)^2$ so that $p_0^{(k)}$ has mean $0$, variance $1$, and baseline $\mmse_g(\gamma) = 1/(1+\gamma)$. A 3-layer $\tanh$ MLP ($128$ units/layer) with Fourier features of $\log\gamma$ is trained per $k$ on $1.8\times 10^5$ pairs ($3\times 10^4$ samples $\times 6$ noise draws, $\gamma$ log-uniform on $[10^{-3}, 10^5]$, Adam, batch $1024$, $25$ epochs) and evaluated via Tweedie's formula on $1.2\times 10^5$ fresh samples across $48$ log-spaced $\gamma_j \in [10^{-2}, 10^3]$ using the log-scale trapezoid rule $\CF = \int \gamma\,c(\gamma)\,\dd(\log\gamma)$. By the least-squares Pythagorean identity around $\hat{x}_0^{\mathrm{exact}} = \E[x_0 \mid x_t]$, any learned predictor $\hat{x}_0^\theta$ obeys $\mmse_p^{\mathrm{learned}}(\gamma) = \mmse_p^{\mathrm{exact}}(\gamma) + \E\|\hat{x}_0^{\mathrm{exact}} - \hat{x}_0^\theta\|^2$, so
\begin{equation}
\begin{aligned}
c^{\mathrm{learned}}(\gamma) &= c^{\mathrm{exact}}(\gamma) - \tfrac{1}{2}\,\E\big\|\hat{x}_0^{\mathrm{exact}}(x_t,t) - \hat{x}_0^\theta(x_t,t)\big\|^2 \\
&\le c^{\mathrm{exact}}(\gamma).
\end{aligned}
\label{eq:em_downward_bias}
\end{equation}
Nonzero approximation error therefore biases $\CF^{\mathrm{learned}}$ downward in population expectation, consistent with the negative offset in Fig.~\ref{fig:hump} and the $k=1$ calibration value $\CF^{\mathrm{learned}}(1) = -0.026 \pm 0.001$ nats ($\Phi = 0.026$ nats).



\section*{Data \& Code Availability}
The model and scripts underlying the figures are available at: \\
\url{https://github.com/neurovium/GCC}.

\section*{References}
\bibliography{GCC}

@inproceedings{Shol2015,
  author = {Sohl-Dickstein, Jascha and Weiss, Eric A. and Maheswaranathan, Niru and Ganguli, Surya},
  title = {Deep unsupervised learning using nonequilibrium thermodynamics},
  year = {2015},
  publisher = {JMLR.org},
  booktitle = {Proceedings of the 32nd International Conference on International Conference on Machine Learning - Volume 37},
  pages = {2256--2265},
  series = {ICML'15}
}

@inproceedings{Kong2023,
  author    = {Kong, Xianghao and Brekelmans, Rob and {Ver Steeg}, Greg},
  title     = {Information-Theoretic Diffusion},
  booktitle = {International Conference on Learning Representations},
  year      = {2023},
  url       = {https://arxiv.org/abs/2302.03792}
}

@misc{Stanczuk2022,
  author        = {Stanczuk, Jan and Batzolis, Georgios and Deveney, Teo and Sch{\"o}nlieb, Carola-Bibiane},
  title         = {Your diffusion model secretly knows the dimension of the data manifold},
  year          = {2022},
  eprint        = {2212.12611},
  archivePrefix = {arXiv},
  url           = {https://arxiv.org/abs/2212.12611}
}

@inproceedings{Chen2018,
 author = {Chen, Ricky T. Q. and Rubanova, Yulia and Bettencourt, Jesse and Duvenaud, David K},
 booktitle = {Advances in Neural Information Processing Systems},
 title = {Neural Ordinary Differential Equations},
 volume = {31},
 year = {2018}
}

@article{Shannon1948,
author = {Shannon, C. E.},
title = {A Mathematical Theory of Communication},
journal = {Bell System Technical Journal},
volume = {27},
number = {3},
pages = {379-423},
year = {1948},
doi = {https://doi.org/10.1002/j.1538-7305.1948.tb01338.x}
}

@article{Kolmogorov1968,
author = {A. N. Kolmogorov},
title = {Three approaches to the quantitative definition of information},
journal = {International Journal of Computer Mathematics},
volume = {2},
number = {1-4},
pages = {157--168},
year = {1968},
doi = {10.1080/00207166808803030}
}

@inproceedings{Bennett1988,
author = {Bennett, Charles H.},
title = {Logical depth and physical complexity},
year = {1988},
publisher = {Oxford University Press, Inc.},
booktitle = {A Half-Century Survey on The Universal Turing Machine},
pages = {227--257}
}

@article{Gellman1996,
author = {Gell-Mann, Murray and Lloyd, Seth},
title = {Information measures, effective complexity, and total information},
journal = {Complexity},
volume = {2},
number = {1},
pages = {44-52},
year = {1996},
doi = {https://doi.org/10.1002/(SICI)1099-0526(199609/10)2:1<44::AID-CPLX10>3.0.CO;2-X}
}

@article{Crutchfield1989,
  title = {Inferring statistical complexity},
  author = {Crutchfield, James P. and Young, Karl},
  journal = {Phys. Rev. Lett.},
  volume = {63},
  issue = {2},
  pages = {105--108},
  year = {1989},
  doi = {10.1103/PhysRevLett.63.105}
}

@Article{Grassberger1986,
author={Grassberger, Peter},
title={Toward a quantitative theory of self-generated complexity},
journal={International Journal of Theoretical Physics},
year={1986},
volume={25},
number={9},
pages={907-938},
doi={10.1007/BF00668821}
}

@article{Feldman1998,
title = {Measures of statistical complexity: Why?},
journal = {Physics Letters A},
volume = {238},
number = {4},
pages = {244-252},
year = {1998},
doi = {https://doi.org/10.1016/S0375-9601(97)00855-4},
author = {David P Feldman and James P Crutchfield}
}

@article{Lloyd1988,
title = {Complexity as thermodynamic depth},
journal = {Annals of Physics},
volume = {188},
number = {1},
pages = {186-213},
year = {1988},
doi = {https://doi.org/10.1016/0003-4916(88)90094-2},
author = {Seth Lloyd and Heinz Pagels}
}

@ARTICLE{Bialek2001,
  author={Bialek, William and Nemenman, Ilya and Tishby, Naftali},
  journal={Neural Computation},
  title={Predictability, Complexity, and Learning},
  year={2001},
  volume={13},
  number={11},
  pages={2409-2463},
  doi={10.1162/089976601753195969}
}

@Article{Crutchfield2012,
author={Crutchfield, James P.},
title={Between order and chaos},
journal={Nature Physics},
year={2012},
volume={8},
number={1},
pages={17-24},
doi={10.1038/nphys2190}
}

@ARTICLE{Lloyd2001,
  author={Lloyd, Seth},
  journal={IEEE Control Systems Magazine},
  title={Measures of complexity: a nonexhaustive list},
  year={2001},
  volume={21},
  number={4},
  pages={7-8},
  doi={10.1109/MCS.2001.939938}
}

@article{Prokopenko2009,
author = {Prokopenko, Mikhail and Boschetti, Fabio and Ryan, Alex J.},
title = {An information-theoretic primer on complexity, self-organization, and emergence},
journal = {Complexity},
volume = {15},
number = {1},
pages = {11-28},
doi = {https://doi.org/10.1002/cplx.20249},
year = {2009}
}

@misc{SM,
  year = {2026},
  note = {See the Supplemental Material accompanying this article for complete proofs, per-sample decompositions and flow-deviation representation, baseline hierarchy, verified mixture worksheet, and experimental details.}
}

@misc{Dehghani2025, 
    title={Compression, Regularity, Randomness and Emergent Structure: Rethinking Physical Complexity in the Data-Driven Era}, 
    author={Nima Dehghani},
    year={2025},
    eprint={2505.07222},
    archivePrefix={arXiv},
    url={https://arxiv.org/abs/2505.07222}, 
    note   = {companion article}
}

@article{Anderson1982, 
  author  = {Anderson, Brian D. O.},
  title   = {Reverse-time diffusion equation models},
  journal = {Stochastic Processes and their Applications},
  volume  = {12},
  number  = {3},
  pages   = {313--326},
  year    = {1982},
  doi     = {10.1016/0304-4149(82)90051-5}
}

@inproceedings{Ho2020, 
  author    = {Ho, Jonathan and Jain, Ajay and Abbeel, Pieter},
  title     = {Denoising Diffusion Probabilistic Models},
  booktitle = {Advances in Neural Information Processing Systems},
  volume    = {33},
  year      = {2020}
}

@inproceedings{Song2021,
  author    = {Song, Yang and Sohl-Dickstein, Jascha and Kingma, Diederik P. and Kumar, Abhishek and Ermon, Stefano and Poole, Ben},
  title     = {Score-Based Generative Modeling through Stochastic Differential Equations},
  booktitle = {International Conference on Learning Representations},
  year      = {2021}
}

@article{Hyvarinen2005, 
  author  = {Hyv{\"a}rinen, Aapo},
  title   = {Estimation of Non-Normalized Statistical Models by Score Matching},
  journal = {Journal of Machine Learning Research},
  volume  = {6},
  pages   = {695--709},
  year    = {2005},
   url     ={http://jmlr.org/papers/v6/hyvarinen05a.html}
}

@article{Vincent2011,
  author  = {Vincent, Pascal},
  title   = {A Connection Between Score Matching and Denoising Autoencoders},
  journal = {Neural Computation},
  volume  = {23},
  number  = {7},
  pages   = {1661--1674},
  year    = {2011},
  doi     = {10.1162/NECO_a_00142}
}

@article{Guo2005,
  author  = {Guo, Dongning and Shamai, Shlomo and Verd{\'u}, Sergio},
  title   = {Mutual Information and Minimum Mean-Square Error in {G}aussian Channels},
  journal = {IEEE Transactions on Information Theory},
  volume  = {51},
  number  = {4},
  pages   = {1261--1282},
  year    = {2005},
  doi     = {10.1109/TIT.2005.844072}
}

@article{Verdu2010, 
  author  = {Verd{\'u}, Sergio},
  title   = {Mismatched Estimation and Relative Entropy},
  journal = {IEEE Transactions on Information Theory},
  volume  = {56},
  number  = {8},
  pages   = {3712--3720},
  year    = {2010},
  doi     = {10.1109/TIT.2010.2050800}
}

@inproceedings{Stanczuk2024, 
  author    = {Stanczuk, Jan P. and Batzolis, Georgios and Deveney, Teo and Sch{\"o}nlieb, Carola-Bibiane},
  title     = {Diffusion Models Encode the Intrinsic Dimension of Data Manifolds},
  booktitle = {International Conference on Machine Learning},
  year      = {2024}
}

@article{Stam1959,
  author  = {Stam, A. J.},
  title   = {Some inequalities satisfied by the quantities of information of {F}isher and {S}hannon},
  journal = {Information and Control},
  volume  = {2},
  number  = {2},
  pages   = {101--112},
  year    = {1959},
  doi     = {10.1016/S0019-9958(59)90348-1}
}

@article{Cramer1936, 
  author  = {Cram{\'e}r, Harald},
  title   = {{\"U}ber eine Eigenschaft der normalen Verteilungsfunktion},
  journal = {Mathematische Zeitschrift},
  volume  = {41},
  pages   = {405--414},
  year    = {1936},
  doi     = {10.1007/BF01180430}
}

@article{Efron2011, 
  author  = {Efron, Bradley},
  title   = {Tweedie's Formula and Selection Bias},
  journal = {Journal of the American Statistical Association},
  volume  = {106},
  number  = {496},
  pages   = {1602--1614},
  year    = {2011},
  doi     = {10.1198/jasa.2011.tm11181}
}

@incollection{Robbins1956, 
  author    = {Robbins, Herbert},
  title     = {An Empirical {B}ayes Approach to Statistics},
  booktitle = {Proceedings of the Third Berkeley Symposium on Mathematical Statistics and Probability},
  volume    = {1},
  pages     = {157--163},
  publisher = {University of California Press},
  year      = {1956}
}

@inproceedings{Grathwohl2019, 
  author    = {Grathwohl, Will and Chen, Ricky T. Q. and Bettencourt, Jesse and Sutskever, Ilya and Duvenaud, David},
  title     = {{FFJORD}: Free-form Continuous Dynamics for Scalable Reversible Generative Models},
  booktitle = {International Conference on Learning Representations},
  year      = {2019}
}

@article{Comon1994, 
  author  = {Comon, Pierre},
  title   = {Independent component analysis, A new concept?},
  journal = {Signal Processing},
  volume  = {36},
  number  = {3},
  pages   = {287--314},
  year    = {1994},
  doi     = {10.1016/0165-1684(94)90029-9}
}

\onecolumngrid
\clearpage
\setcounter{section}{0}
\setcounter{equation}{0}
\setcounter{figure}{0}
\setcounter{table}{0}
\setcounter{secnumdepth}{2}
\renewcommand{\thesection}{S\arabic{section}}
\renewcommand{\theequation}{S\arabic{equation}}
\renewcommand{\thefigure}{S\arabic{figure}}
\renewcommand{\thetable}{S\arabic{table}}
\renewcommand{\theHsection}{supp.\arabic{section}}
\renewcommand{\theHequation}{supp.\arabic{equation}}
\renewcommand{\theHfigure}{supp.\arabic{figure}}
\renewcommand{\theHtable}{supp.\arabic{table}}
\pdfbookmark[0]{Supplemental Material}{supplement}
\begin{center}
{\Large\bfseries Supplemental Material for\\[3pt]
``A Generative Computational Calculus of Physical Complexity''\par}
\vspace{1em}
{\large Nima Dehghani\par}
\vspace{0.5em}
{\small McGovern Institute for Brain Research, Massachusetts Institute of Technology, Cambridge, MA 02139, USA\\
NSF AI Institute for Artificial Intelligence and Fundamental Interactions, Massachusetts Institute of Technology, Cambridge, MA 02139, USA\par}
\end{center}
\begin{quotation}
\small

\noindent We develop the complete mathematical formalism of the \emph{generative computational calculus} of physical complexity: a framework in which the forward (data\,$\to$\,noise) and reverse (noise\,$\to$\,data) processes of a score-based diffusion model serve as exact inverse arms---in analogy with differentiation and integration---and in which randomness, regularity, and complexity are quantified as coordinated functionals of the diffusion trajectory computed from a single trained score model. We provide complete definitions of the three axis functionals, prove that the canonical excess Fisher complexity functional $\CF$ is affine-invariant, vanishes on point masses and Gaussian laws, and is strictly positive away from the Gaussian family under finite second-moment assumptions, and establish the unification identity equating $\CF$ to the integrated \emph{denoising advantage} over the data's Gaussian shadow and hence to the negentropy $\KL{p_0}{g_0}$. This identity simultaneously validates the calculus (a trajectory-defined effort functional collapses to an exact state function of the endpoints, just as $\int_a^b f'(x)\,\dd x = f(b)-f(a)$ validates ordinary calculus), exposes the limitation of any scalar summary, and directs attention to the genuinely new trajectory objects: the scale-resolved complexity density $c(\gamma)$, manifold codimension extraction, per-sample score-residual and excess-velocity decompositions, path-curvature functionals, and a Pythagorean baseline hierarchy that decomposes structure into additive orders. All proofs are given in full, the symmetric bimodal mixture worksheet is derived and numerically verified end-to-end, and the final sections establish the downward-bias theorem for learned denoisers and document the mode-filling experiment of the main Letter.

\end{quotation}

\section*{Contents}
{\small\setlength{\parskip}{2pt}
\noindent{\bfseries \hyperref[supp:sec:setup]{S1. Setup, Forward Channel, and the Natural SNR Clock}}\enspace\dotfill\enspace\pageref{supp:sec:setup}\par
\noindent{\bfseries \hyperref[supp:sec:arms]{S2. The Two Arms and the Fundamental Inversion Theorems}}\enspace\dotfill\enspace\pageref{supp:sec:arms}\par
\noindent{\bfseries \hyperref[supp:sec:coarse]{S3. The Forward Arm as a Canonical Coarse-Graining Filtration}}\enspace\dotfill\enspace\pageref{supp:sec:coarse}\par
\noindent{\bfseries \hyperref[supp:sec:functionals]{S4. The Three Coordinated Axis Functionals}}\enspace\dotfill\enspace\pageref{supp:sec:functionals}\par
\noindent\hspace*{1.5em}{\hyperref[supp:sec:codelength]{A. Randomness axis: exact codelength \texorpdfstring{$\code$}{L}}}\enspace\dotfill\enspace\pageref{supp:sec:codelength}\par
\noindent\hspace*{1.5em}{\hyperref[supp:sec:regularity]{B. Regularity axis: the structure-decay spectrum \texorpdfstring{$\rho(\gamma)$}{rho(gamma)}}}\enspace\dotfill\enspace\pageref{supp:sec:regularity}\par
\noindent\hspace*{1.5em}{\hyperref[supp:sec:complexity]{C. Complexity axis: excess Fisher information and reconstruction effort}}\enspace\dotfill\enspace\pageref{supp:sec:complexity}\par
\noindent{\bfseries \hyperref[supp:sec:onehump]{S5. Endpoint-Vanishing and Non-Gaussian Positivity: Complete Proofs}}\enspace\dotfill\enspace\pageref{supp:sec:onehump}\par
\noindent\hspace*{1.5em}{\hyperref[supp:toc:lemmas]{A. Three structural lemmas}}\enspace\dotfill\enspace\pageref{supp:toc:lemmas}\par
\noindent\hspace*{1.5em}{\hyperref[supp:toc:endpoint]{B. The endpoint-vanishing theorem}}\enspace\dotfill\enspace\pageref{supp:toc:endpoint}\par
\noindent{\bfseries \hyperref[supp:sec:unification]{S6. The Unification Identity, Scale Density \texorpdfstring{$c(\gamma)$}{c(gamma)}, and Manifold Codimension}}\enspace\dotfill\enspace\pageref{supp:sec:unification}\par
\noindent{\bfseries \hyperref[supp:sec:persample]{S7. Per-Sample Decompositions and Excess Reconstruction Velocity}}\enspace\dotfill\enspace\pageref{supp:sec:persample}\par
\noindent{\bfseries \hyperref[supp:sec:mixture]{S8. Worked Example: Symmetric Bimodal Gaussian Mixture (Verified End-to-End)}}\enspace\dotfill\enspace\pageref{supp:sec:mixture}\par
\noindent{\bfseries \hyperref[supp:sec:baselines]{S9. The Pythagorean Baseline Hierarchy: Structure by Orders}}\enspace\dotfill\enspace\pageref{supp:sec:baselines}\par
\noindent{\bfseries \hyperref[supp:sec:operations]{S10. Derived Operations: Why It Is a Calculus}}\enspace\dotfill\enspace\pageref{supp:sec:operations}\par
\noindent{\bfseries \hyperref[supp:sec:estimation]{S11. Estimation Status, Model-Relativity, and the Downward-Bias Theorem}}\enspace\dotfill\enspace\pageref{supp:sec:estimation}\par
\noindent{\bfseries \hyperref[supp:sec:experiment]{S12. Learned-Model Experiment: Standardized Mode-Filling Protocol and Results}}\enspace\dotfill\enspace\pageref{supp:sec:experiment}\par
}
\vspace{1em}
\hrule
\vspace{1em}

\section{Setup, Forward Channel, and the Natural SNR Clock}\label{supp:sec:setup}

Let the clean data be a random vector $x_0 \in \R^d$ with probability law $p_0 \equiv p_{\mathrm{data}}$ satisfying only the standing hypothesis of finite second moments, $\E_{p_0}[\|x_0\|^2] < \infty$, with mean $m_0 := \E_{p_0}[x_0]$ and covariance $\Sigma_0 := \E_{p_0}[(x_0 - m_0)(x_0 - m_0)^\top]$. All constructions below are defined relative to a forward noising process and a score field; the deliberate nature of this model-relativity is analyzed in \S\ref{supp:sec:estimation}.

\paragraph{Forward SDE.} We adopt the variance-preserving (VP) Ornstein--Uhlenbeck (OU) flow on $t \in [0,1]$:
\begin{equation}
\dd x_t = -\tfrac{1}{2}\beta(t)\, x_t\, \dd t + \sqrt{\beta(t)}\, \dd W_t,
\qquad x_0 \sim p_0,
\label{supp:eq:forward}
\end{equation}
where $x_t \in \R^d$ is the state at diffusion time $t$, $\beta(t) > 0$ is a noise schedule continuous on interior times (with a possible nonintegrable terminal limit for the idealized full-SNR construction) controlling the rate of structure dissolution, $W_t$ is a standard $d$-dimensional Wiener process independent of $x_0$, and $p_t$ denotes the marginal law of $x_t$. The linear drift $-\frac{1}{2}\beta(t)x_t$ contracts the state toward the origin while the diffusion term $\sqrt{\beta(t)}\,\dd W_t$ injects isotropic thermal fluctuation; their balance drives $p_t \to \mathcal{N}(0,I_d)$ in the complete-noising limit $\int_0^t\beta(u)\,\dd u\to\infty$. With a finite integrated noise schedule, the terminal law is only approximately stationary. The terminal law $\mathcal{N}(0, I_d)$ serves as the \emph{equilibrium reference measure}---the state of zero structure.

\paragraph{Why the VP--OU SDE.} Any smooth interpolation from $p_0$ to a tractable reference law would suffice formally, but the VP--OU process is canonical for three physical and information-theoretic reasons: (i) its conditional transition kernel is isotropic Gaussian in closed form; (ii) its stationary equilibrium is the maximum-entropy distribution at unit variance, so ``fully dissolved'' coincides with ``maximally random''; and (iii) every time slice is an additive white Gaussian noise (AWGN) channel, unlocking the exact information--estimation identities of \S\ref{supp:sec:regularity} and \S\ref{supp:sec:unification}.

\paragraph{Transition kernel and variance balance.} Conditioning on $x_0$, the linear SDE~\eqref{supp:eq:forward} has mean $\E[x_t \mid x_0] = \alpha_t x_0$ with $\alpha_t = \exp(-\frac{1}{2}\int_0^t \beta(u)\,\dd u) \in (0,1]$, while the conditional per-coordinate variance $v(t) = \E[(x_{t,i} - \alpha_t x_{0,i})^2 \mid x_0]$ obeys the exact It\^o balance ODE $\dot{v}(t) = -\beta(t)v(t) + \beta(t)$ with $v(0) = 0$, whose solution is $v(t) = 1 - \alpha_t^2 =: \sigma_t^2$. Thus:
\begin{equation}
q(x_t \mid x_0) = \mathcal{N}\big(x_t;\ \alpha_t x_0,\ \sigma_t^2 I_d\big)
\quad\Longleftrightarrow\quad
x_t = \alpha_t x_0 + \sigma_t \varepsilon,
\qquad
\alpha_t = e^{-\frac{1}{2}\int_0^t \beta(u)\,\dd u},
\qquad
\sigma_t^2 = 1 - \alpha_t^2,
\label{supp:eq:kernel}
\end{equation}
where $\varepsilon \sim \mathcal{N}(0, I_d)$ is independent of $x_0$. Taking expectations over $x_0 \sim p_0$ yields the marginal moments at time $t$:
\begin{equation}
m_t := \E_{p_t}[x_t] = \alpha_t m_0,
\qquad
\Sigma_t := \mathrm{Cov}_{p_t}(x_t) = \alpha_t^2 \Sigma_0 + \sigma_t^2 I_d.
\label{supp:eq:marginal_moments}
\end{equation}
In particular, if $g_0 := \mathcal{N}(m_0, \Sigma_0)$ denotes the moment-matched \emph{Gaussian shadow} of $p_0$, then diffusing $g_0$ forward to time $t$ via Eq.~\eqref{supp:eq:kernel} produces $\mathcal{N}(\alpha_t m_0, \alpha_t^2 \Sigma_0 + \sigma_t^2 I_d)$, which is precisely the moment-matched Gaussian shadow $g_t := \mathcal{N}(m_t, \Sigma_t)$ of $p_t$. That is, \emph{taking the Gaussian shadow commutes with forward diffusion}: $g_t$ is itself a valid solution trajectory of the forward Fokker--Planck equation.

\paragraph{The natural clock: Signal-to-Noise Ratio ($\gamma$).} Dividing $x_t = \alpha_t x_0 + \sigma_t \varepsilon$ by $\sigma_t > 0$ yields the canonical AWGN channel $y_\gamma := x_t/\sigma_t = \sqrt{\gamma}\,x_0 + \varepsilon$, parameterized by the signal-to-noise ratio
\begin{equation}
\gamma(t) := \snr(t) = \frac{\alpha_t^2}{\sigma_t^2} \quad \Longleftrightarrow \quad \alpha_t^2 = \frac{\gamma}{1+\gamma}, \qquad \sigma_t^2 = \frac{1}{1+\gamma}.
\label{supp:eq:snr_def}
\end{equation}
Notice that $\gamma(t)$ decreases strictly monotonically from $\gamma(0)=\infty$ toward zero in the complete-noising limit (but reaches a positive $\gamma(1)$ under a finite noise schedule), thereby eliminating the arbitrary time parameterization $\beta(t)$: any two schedules passing through the same value of $\gamma$ induce the exact same marginal channel $x_0 \to y_\gamma$. Scale, in this calculus, \emph{is} signal-to-noise ratio. Differentiating $\gamma(t) = \alpha_t^2/\sigma_t^2$ using $\frac{\dd}{\dd t}(\alpha_t^2) = -\beta(t)\alpha_t^2$, $\frac{\dd}{\dd t}(\sigma_t^2) = +\beta(t)\alpha_t^2$, and $\alpha_t^2 + \sigma_t^2 = 1$ yields the fundamental clock-change Jacobian used throughout the theory:
\begin{equation}
\frac{\dd \gamma}{\dd t}
= \frac{(-\beta \alpha_t^2)\,\sigma_t^2 - \alpha_t^2\,(\beta\alpha_t^2)}{\sigma_t^4}
= -\,\beta(t)\,\frac{\alpha_t^2}{\sigma_t^4}
= -\,\beta(t)\,\gamma(1+\gamma)
\quad\Longleftrightarrow\quad
\beta(t)\,\dd t = -\,\frac{\sigma_t^4}{\alpha_t^2}\,\dd\gamma = -\,\frac{1}{\gamma(1+\gamma)}\,\dd\gamma.
\label{supp:eq:clock}
\end{equation}

\paragraph{Density evolution and the score field.} The marginals $p_t(x)$ obey the Fokker--Planck (drift--diffusion) PDE
\begin{equation}
\partial_t p_t(x) = \nabla_x\!\cdot\!\Big(\tfrac{1}{2}\beta(t)\, x\, p_t(x)\Big) + \tfrac{1}{2}\beta(t)\, \Delta p_t(x),
\label{supp:eq:fp}
\end{equation}
which expresses the forward arm as the smoothing semigroup of a parabolic diffusion PDE acting on $p_0$. The central learned object of the calculus is the marginal \emph{score field}
\begin{equation}
s(x,t) := \nabla_x \log p_t(x) = \frac{\nabla_x p_t(x)}{p_t(x)},
\end{equation}
approximated by a neural network $s_\theta(x,t)$ trained via denoising score matching~\cite{Vincent2011}:
\begin{equation}
\mathcal{L}_{\mathrm{DSM}}(\theta) = \E_{t,\,x_0,\,\varepsilon}\Big[\lambda(t)\,\big\| s_\theta(\alpha_t x_0 + \sigma_t\varepsilon,\ t) + \varepsilon/\sigma_t \big\|^2\Big],
\qquad \varepsilon \sim \mathcal{N}(0,I_d),
\label{supp:eq:dsm}
\end{equation}
with positive weighting $\lambda(t) > 0$. By the conditional-expectation Pythagorean theorem and Lemma~\ref{supp:lem:smoothing} below ($s(x_t,t) = \E[-\varepsilon/\sigma_t \mid x_t]$), the objective in Eq.~\eqref{supp:eq:dsm} differs from the explicit $L^2(p_t)$ error $\E_{p_t}\|s_\theta(x_t,t) - s(x_t,t)\|^2$ only by a $\theta$-independent constant. The score is the universal primitive of the calculus for three reasons: it reverses the diffusion (Theorem~\ref{supp:thm:anderson}), it furnishes the Bayes-optimal denoiser via Tweedie's identity~\eqref{supp:eq:tweedie}, and its squared norm is the Fisher information $J(p_t) = \E_{p_t}\|s(x_t,t)\|^2$, linking directly to non-equilibrium entropy production (\S\ref{supp:sec:complexity}).

\section{The Two Arms and the Fundamental Inversion Theorems}\label{supp:sec:arms}

The calculus is built from a \emph{dissolution operator} (forward arm) and a \emph{reconstruction operator} (reverse arm), coupled by two exact inversion theorems that play the role of the Fundamental Theorem of Calculus.

\begin{definition}[Forward / dissolution arm]\label{supp:def:forward}
For $0 \le a < b \le 1$, the dissolution operator on probability laws is $\mathcal{D}_{a\to b}[p_a] = p_b$, realized on samples by the closed-form Gaussian transition $x_b \sim \mathcal{N}(\alpha_{b|a}\, x_a,\ \sigma^2_{b|a} I_d)$ with $\alpha_{b|a} = \alpha_b/\alpha_a$ and $\sigma^2_{b|a} = \sigma_b^2 - \alpha_{b|a}^2 \sigma_a^2 = 1 - \alpha_b^2/\alpha_a^2$. It requires no learning: $\mathcal{D}$ is the differentiation-like arm that destroys detail at a controlled rate across scales.
\end{definition}

\begin{definition}[Reverse / reconstruction arm]\label{supp:def:reverse}
The reconstruction operator $\mathcal{R}_{b\to a}$ ($b > a$) has two exact realizations:
\begin{enumerate}[label=(\alph*),itemsep=2pt]
\item \emph{Stochastic (Anderson) realization}, for distributional transport and ensemble sampling:
\begin{equation}
\dd x_t = \Big[-\tfrac{1}{2}\beta(t)\,x_t - \beta(t)\, s(x_t,t)\Big]\dd t + \sqrt{\beta(t)}\,\dd \bar{W}_t,
\qquad t: 1 \to 0,
\label{supp:eq:revsde}
\end{equation}
where $\bar{W}_t$ is a reverse-time standard Wiener process in $\R^d$.
\item \emph{Deterministic (probability-flow ODE) realization}, for pointwise per-sample transport:
\begin{equation}
\frac{\dd x_t}{\dd t} = v(x_t,t) := -\tfrac{1}{2}\beta(t)\big[x_t + s(x_t,t)\big].
\label{supp:eq:pfode}
\end{equation}
Here $v(x,t)$ is the probability-flow velocity field; integrating Eq.~\eqref{supp:eq:pfode} from $t=b$ to $t=a$ defines the deterministic flow map $\Phi_{b\to a}: \R^d \to \R^d$.
\end{enumerate}
\end{definition}

\begin{theorem}[Exact inversion in distribution; Anderson~\cite{Anderson1982}]\label{supp:thm:anderson}
If $s(x,t) = \nabla_x\log p_t(x)$ for all $t \in (0,1]$, the reverse SDE~\eqref{supp:eq:revsde} initialized at $x_1 \sim p_1$ produces marginals equal to $p_t$ for all $t \in [0,1]$; in particular, $\mathcal{R}_{1\to 0}\circ\mathcal{D}_{0\to 1} = \mathrm{id}$ on probability laws.
\end{theorem}

\begin{theorem}[Exact pointwise inversion via the probability-flow ODE]\label{supp:thm:flow}
For every interior time $t\in(0,1)$, the deterministic ODE~\eqref{supp:eq:pfode} satisfies the same marginal continuity PDE as the Fokker--Planck equation~\eqref{supp:eq:fp}. Under standard nonexplosion conditions, it generates a smooth bijection $\Phi_{a\to b}: \R^d \to \R^d$ for $0<a<b<1$, with $\Phi_{b\to a}=\Phi_{a\to b}^{-1}$ and pushforward $(\Phi_{a\to b})_\#p_a=p_b$. At $t=0$ for singular $p_0$, or at a completely noised terminal endpoint, a smooth invertible endpoint map need not exist.
\end{theorem}
\begin{proof}
Using $\Delta p_t = \nabla_x\cdot(\nabla_x p_t) = \nabla_x\cdot(p_t \nabla_x\log p_t) = \nabla_x\cdot(p_t s)$, the Fokker--Planck PDE~\eqref{supp:eq:fp} rewrites identically as the Liouville transport equation for the velocity field $v(x,t) = -\frac{1}{2}\beta(t)[x + s(x,t)]$:
\[
\partial_t p_t(x) = \nabla_x\!\cdot\!\Big(\tfrac{1}{2}\beta(t)\big[x + s(x,t)\big] p_t(x)\Big) = -\nabla_x\!\cdot\!\big(p_t(x)\,v(x,t)\big).
\]
For $t\in(0,1)$ the smoothing lemma gives a smooth positive density and hence a locally smooth velocity field. Picard--Lindel\"of ensures local uniqueness of trajectories; assuming nonexplosion over a compact interior time interval gives the stated invertible transport maps.
\end{proof}

Theorem~\ref{supp:thm:anderson} guarantees ensemble-level inversion, while Theorem~\ref{supp:thm:flow} supplies a canonical, invertible change of coordinates between the data manifold and the Gaussian reference frame \emph{pointwise}, ensuring that per-sample quantities---the codelength of a specific sample $x_0$, or the reconstruction effort along its trajectory---are mathematically well-defined.

\section{The Forward Arm as a Canonical Coarse-Graining Filtration}\label{supp:sec:coarse}

As emphasized in the companion article~\cite{Dehghani2025} following Lloyd and Pagels~\cite{Lloyd1988} and Gell-Mann and Lloyd~\cite{Gellman1996}, any classical measure of effective complexity or thermodynamic depth must first posit a coarse-graining map $\pi:\Omega_{\mathrm{micro}}\to\Omega_{\mathrm{macro}}$ to separate regularities from noise---and the arbitrariness of choosing $\pi$ is a foundational vulnerability. The forward diffusion arm resolves this arbitrariness by replacing a single partition with a canonical one-parameter filtration.

\begin{definition}[Diffusion coarse-graining filtration]
For each $t\in[0,1]$, define the stochastic coarse-graining operator $\pi_t : x_0 \mapsto x_t = \alpha_t x_0 + \sigma_t \varepsilon$, $\varepsilon\sim\mathcal{N}(0,I_d)$, whose resolution is indexed schedule-independently by $\gamma(t) = \alpha_t^2/\sigma_t^2$.
\end{definition}

\begin{proposition}[Monotone information filtration]\label{supp:prop:dpi}
By Definition~\ref{supp:def:forward}, for any $0 \le t < t' \le 1$, $x_0 \to x_t \to x_{t'}$ forms a Markov chain ($x_{t'} = \alpha_{t'|t}x_t + \sigma_{t'|t}\varepsilon'$ with $\varepsilon'$ independent of $(x_0, x_t)$). By the data-processing inequality, mutual information decays monotonically along the forward arm:
\[
I(x_0; x_{t'}) \;\le\; I(x_0; x_t) \qquad (t' > t \;\Longleftrightarrow\; \gamma(t') < \gamma(t)),
\]
sweeping continuously from the small-noise mutual-information limit (which may diverge for continuous data) toward zero in the complete-noising limit; under a finite schedule, $I(x_0;x_1)$ generally remains positive.
\end{proposition}

Rather than privileging a single hand-chosen scale, the calculus sweeps through every resolution between micro and macro and records the exact rate at which structure is lost (\S\ref{supp:sec:regularity}) and reconstructed (\S\ref{supp:sec:complexity}) as a function of $\gamma$.

\section{The Three Coordinated Axis Functionals}\label{supp:sec:functionals}

All three axis functionals---randomness $\code$, regularity $\rho$, and complexity $\CF$---are readouts of the single marginal score field $s(x,t)$.

\subsection{Randomness axis: exact codelength \texorpdfstring{$\code$}{L}}\label{supp:sec:codelength}

\begin{definition}[Exact per-sample codelength]\label{supp:def:codelength}
Along the deterministic probability-flow trajectory $x_t = \Phi_{0\to t}(x_0)$ of Eq.~\eqref{supp:eq:pfode}, the material time derivative of $\log p_t(x_t)$ is given by the Liouville continuity equation $\partial_t p_t = -\nabla_x\cdot(p_t v) = -\nabla_x p_t \cdot v - p_t\nabla_x\cdot v$:
\[
\frac{\dd}{\dd t}\log p_t(x_t) = \frac{1}{p_t(x_t)}\Big[\partial_t p_t(x_t) + \nabla_x p_t(x_t)\cdot \dot{x}_t\Big] = -\nabla_x\!\cdot v(x_t,t).
\]
Integrating from $t=0$ to $t=1$ yields the exact log-likelihood and \emph{codelength} $\code(x_0)$ (in bits per dimension):
\begin{equation}
-\log p_\theta(x_0) = -\log p_1\big(\Phi_{0\to1}(x_0)\big) - \int_0^1 \nabla_x\!\cdot v\big(x_t,t\big)\,\dd t,
\qquad
\code(x_0) := -\frac{\log_2 p_\theta(x_0)}{d} = -\frac{\log p_\theta(x_0)}{d\ln 2}.
\label{supp:eq:nll}
\end{equation}
\end{definition}

Here $\Phi_{0\to1}(x_0)$ is the sample's terminal coordinate, with $p_1$ approaching $\mathcal{N}(0,I_d)$ in the complete-noising limit and $\int_0^1 \nabla_x\cdot v\,\dd t$ accounts for log-volume compression along the transport path. Two properties motivate this form: (i) \emph{exactness} for $p_\theta$ (avoiding loose variational bounds), and (ii) \emph{deliberate monotonicity} in disorder. The companion article's critique---that Shannon entropy and Kolmogorov complexity conflate randomness with complexity---is resolved not by modifying $\code$, but by separating the disorder axis $\code$ from the complexity axis $\CF$.

\subsection{Regularity axis: the structure-decay spectrum \texorpdfstring{$\rho(\gamma)$}{rho(gamma)}}\label{supp:sec:regularity}

Because every time slice of the forward arm is the AWGN channel $y_\gamma = \sqrt{\gamma}\,x_0 + \varepsilon$ at SNR $\gamma = \alpha_t^2/\sigma_t^2$, exact Gaussian-channel information theory applies at every scale.

\begin{definition}[Tweedie optimal denoiser and MMSE profile]
By Tweedie's identity (proved in Lemma~\ref{supp:lem:smoothing} below), the Bayes-optimal minimum mean-square error (MMSE) estimator of $x_0$ given $x_t$ is a direct linear readout of the score:
\begin{equation}
\hat{x}_0(x_t,t) := \E[x_0 \mid x_t] = \frac{x_t + \sigma_t^2\, s(x_t,t)}{\alpha_t},
\qquad
\mmse_p(\gamma) := \E\!\left[\big\|x_0 - \hat{x}_0(x_t,t)\big\|^2\right]_{\snr(t)=\gamma}.
\label{supp:eq:tweedie}
\end{equation}
\end{definition}

\begin{definition}[Structure-decay profile / regularity spectrum]\label{supp:def:spectrum}
Define the cumulative scale-resolved mutual information $R(\gamma)$ and its spectral density $\rho(\gamma)$:
\begin{equation}
R(\gamma) := I(x_0;x_t)\big|_{\snr = \gamma},
\qquad
\rho(\gamma) := \frac{\dd R(\gamma)}{\dd \gamma} = \tfrac{1}{2}\,\mmse_p(\gamma),
\label{supp:eq:rho_def}
\end{equation}
where the second equality is the exact Guo--Shamai--Verd\'u I--MMSE theorem for Gaussian channels~\cite{Guo2005}.
\end{definition}

The density $\rho(\gamma)$ acts as a \emph{spectroscopy of regularity}: coarse-scale macroscopic regularities concentrate $\rho(\gamma)$ at low $\gamma$, fine microscopic detail concentrates it at high $\gamma$, and hierarchical multiscale systems distribute it across decades of $\gamma$. Integrating $\rho(\gamma)$ over a band $[\gamma_1, \gamma_2]$ gives $R[\gamma_1, \gamma_2] = I(x_0; y_{\gamma_2}) - I(x_0; y_{\gamma_1})$, the exact nats of structure resolved within that scale band. For constant data ($x_0 = c$ a.s.), $\mmse_p(\gamma) \equiv 0$ so $\rho(\gamma) \equiv 0$; for standard white Gaussian data ($x_0 \sim \mathcal{N}(0, I_d)$), $\mmse_p(\gamma) = d/(1+\gamma)$ decays featurelessly without preferred scale.

The algebraic bridge linking $\mmse_p(t)$ to the Fisher information $J(p_t) := \E_{p_t}\|\nabla_x \log p_t(x_t)\|^2$ is the following exact relation:

\begin{lemma}[MMSE--Fisher relation]\label{supp:lem:mmsefisher}
At every diffusion time $t \in (0,1)$,
\begin{equation}
\mmse_p(t) = \frac{\sigma_t^2}{\alpha_t^2}\Big(d - \sigma_t^2\, J(p_t)\Big)
\quad\Longleftrightarrow\quad
J(p_t) = \frac{1}{\sigma_t^2}\left(d - \frac{\alpha_t^2}{\sigma_t^2}\,\mmse_p(t)\right).
\label{supp:eq:mmse_fisher_supp}
\end{equation}
\end{lemma}
\begin{proof}
Substituting $x_t = \alpha_t x_0 + \sigma_t\varepsilon$ into Eq.~\eqref{supp:eq:tweedie} gives $\hat{x}_0(x_t,t) - x_0 = (\sigma_t/\alpha_t)(\varepsilon + \sigma_t s(x_t,t))$. Taking the expected squared norm and expanding yields
\[
\mmse_p(t) = \frac{\sigma_t^2}{\alpha_t^2}\,\E\big\|\varepsilon + \sigma_t s(x_t,t)\big\|^2
= \frac{\sigma_t^2}{\alpha_t^2}\Big(\E\|\varepsilon\|^2 + 2\sigma_t\,\E\big[\varepsilon^\top s(x_t,t)\big] + \sigma_t^2\,\E\|s(x_t,t)\|^2\Big).
\]
Here $\E\|\varepsilon\|^2 = d$ and $\E\|s(x_t,t)\|^2 = J(p_t)$. For the cross term, conditioning on $x_t$ via the tower property and applying Tweedie's relation $\E[\varepsilon \mid x_t] = -\sigma_t s(x_t,t)$ (Lemma~\ref{supp:lem:smoothing}) gives $\E[\varepsilon^\top s(x_t,t)] = \E[\E[\varepsilon \mid x_t]^\top s(x_t,t)] = -\sigma_t \E\|s(x_t,t)\|^2 = -\sigma_t J(p_t)$. Summing the three terms inside the parentheses gives $d - 2\sigma_t^2 J(p_t) + \sigma_t^2 J(p_t) = d - \sigma_t^2 J(p_t)$.
\end{proof}

\subsection{Complexity axis: excess Fisher information and reconstruction effort}\label{supp:sec:complexity}

The complexity axis quantifies the nontrivial work performed by the reverse arm---how much the reconstruction flow must do, beyond trivial affine rescaling, to assemble $p_0$ from equilibrium.

\begin{definition}[Canonical excess Fisher complexity $\CF$]\label{supp:def:cf}
Let $J(p_t) = \E_{p_t}\|\nabla_x \log p_t(x)\|^2$ be the Fisher information of the time-$t$ marginal $p_t$, and let $g_t = \mathcal{N}(m_t, \Sigma_t)$ be its moment-matched Gaussian shadow~\eqref{supp:eq:marginal_moments}, for which $J(g_t) = \operatorname{tr}\Sigma_t^{-1}$. Define
\begin{equation}
\CF := \tfrac{1}{2}\int_0^1 \beta(t)\,\big[\,J(p_t) - J(g_t)\,\big]\,\dd t.
\label{supp:eq:cf}
\end{equation}
\end{definition}

\paragraph{Three equivalent physical readings of $\CF$.}
\begin{enumerate}[label=(\arabic*),itemsep=2pt]
\item \emph{Thermodynamic depth (excess entropy production):} Differentiating the differential entropy $h(p_t) = -\int p_t \log p_t\,\dd x$ along the Fokker--Planck PDE~\eqref{supp:eq:fp} via integration by parts yields the VP--OU de Bruijn balance $\frac{\dd}{\dd t}h(p_t) = -\frac{1}{2}\beta(t)d + \frac{1}{2}\beta(t)J(p_t)$. Applying the identical relation to the diffused Gaussian shadow $g_t = \mathcal{D}_{0\to t}[g_0]$ and subtracting cancels the drift contraction term $-\frac{1}{2}\beta(t)d$, yielding
\[
\frac{\dd}{\dd t}\big[h(p_t) - h(g_t)\big] = \tfrac{1}{2}\beta(t)\big[J(p_t) - J(g_t)\big].
\]
The integrand of $\CF$ is thus the exact rate of \emph{excess irreversible entropy production} attributable to dissolving the non-Gaussian structure of $p_0$, providing a computable realization of thermodynamic depth~\cite{Lloyd1988}.
\item \emph{Logical depth (geometric non-affinity of the reconstruction flow):} In the probability-flow ODE~\eqref{supp:eq:pfode}, $v(x,t) = -\frac{1}{2}\beta(t)[x + s(x,t)]$. For Gaussian marginals $g_t$, the score $s_{g_t}(x) = -\Sigma_t^{-1}(x - m_t)$ is affine in $x$ and the reconstruction flow is trivial affine transport. By Lemma~\ref{supp:lem:projection} below, $J(p_t) - J(g_t) = \E_{p_t}\|s(x_t,t) - s_{g_t}(x_t)\|^2$, measuring the squared departure of the score field from affinity---an operational realization of logical depth~\cite{Bennett1988}.
\item \emph{Statistical non-Gaussianity across scales:} By Stam's inequality (Lemma~\ref{supp:lem:stam}), $J(p_t) \ge J(g_t)$ with equality iff $p_t$ is Gaussian, so $\CF$ integrates scale-resolved non-Gaussianity over the full dissolution trajectory.
\end{enumerate}

\begin{definition}[Per-sample companion functionals]\label{supp:def:companions}
Alongside the ensemble functional $\CF$ and its exact per-sample score-residual field $\tilde{c}_F(x_0)$ (\S\ref{supp:sec:persample}), we define two trajectory-level companions for $x_t = \Phi_{0\to t}(x_0)$:
(a) \emph{Path curvature effort:} $\mathcal{C}_{\mathrm{path}}(x_0) := \int_0^1 \|\ddot{x}_t\|\,\dd t$, measuring trajectory non-straightness.
(b) \emph{Adaptive solver work:} $\mathcal{C}_{\mathrm{NFE}}(x_0, \epsilon)$, the number of score function evaluations required by an adaptive ODE solver to integrate $\Phi_{1\to 0}$ to tolerance $\epsilon$---literally the number of computational steps needed to unfold the sample from its compressed noise coordinate.
\end{definition}

\section{Endpoint-Vanishing and Non-Gaussian Positivity: Complete Proofs}\label{supp:sec:onehump}

We first prove the three structural lemmas that remove smoothness assumptions on $p_0$ and establish the $L^2(p_t)$ projection identity, then prove Theorem~\ref{supp:thm:onehump}.

\subsection{Three structural lemmas}\label{supp:toc:lemmas}

\begin{lemma}[Gaussian smoothing bounds Fisher information]\label{supp:lem:smoothing}
For any initial law $p_0$ with finite second moments and any $t \in (0,1]$, the marginal $p_t$ has a $C^\infty$-smooth, everywhere-positive density on $\R^d$, its score admits the conditional-expectation representation
\begin{equation}
s(x,t) \;=\; -\,\frac{1}{\sigma_t}\,\E\!\big[\varepsilon \,\big|\, x_t = x\big],
\qquad \varepsilon := \frac{x_t - \alpha_t x_0}{\sigma_t}\sim\mathcal{N}(0,I_d),
\label{supp:eq:scorecond}
\end{equation}
(equivalently, Tweedie's formula $\E[x_0 \mid x_t = x] = [x + \sigma_t^2 s(x,t)]/\alpha_t$), and consequently
\begin{equation}
J(p_t) \;=\; \frac{1}{\sigma_t^2}\,\E\big\|\E[\varepsilon\mid x_t]\big\|^2 \;\le\; \frac{d}{\sigma_t^2} \;<\; \infty.
\end{equation}
\end{lemma}
\begin{proof}
For every $t \in (0,1]$, $\sigma_t^2 > 0$, so $p_t(x) = \int \mathcal{N}(x;\alpha_t x_0, \sigma_t^2 I_d)\, p_0(\dd x_0)$ is a convolution with a smooth positive Gaussian kernel and is therefore $C^\infty$-smooth and strictly positive everywhere. Differentiating under the integral sign with respect to $x$,
\[
\nabla_x p_t(x) = \int \Big(-\frac{x - \alpha_t x_0}{\sigma_t^2}\Big)\,\mathcal{N}(x;\alpha_t x_0,\sigma_t^2 I_d)\, p_0(\dd x_0),
\]
and dividing by $p_t(x) > 0$ turns the kernel weights into the posterior law $p(\dd x_0\mid x_t = x)$, giving Eq.~\eqref{supp:eq:scorecond}. Writing $x - \alpha_t x_0 = \sigma_t\varepsilon$ and pulling $x$ outside the conditional expectation yields $\sigma_t^2 s(x,t) = -x + \alpha_t\E[x_0 \mid x_t=x]$, proving Tweedie's formula~\eqref{supp:eq:tweedie}. Finally, by conditional Jensen's inequality (conditional expectation is an $L^2$ contraction) and the tower property, $\E\|\E[\varepsilon\mid x_t]\|^2 \le \E[\E[\|\varepsilon\|^2\mid x_t]] = \E\|\varepsilon\|^2 = d$.
\end{proof}

\begin{lemma}[Stam / Cram\'er--Rao inequality]\label{supp:lem:stam}
Let $p$ be a smooth positive density on $\R^d$ with mean $m$, nonsingular covariance $\Sigma \succ 0$, finite Fisher information $J(p) < \infty$, and finite second moments. Then $J(p) \ge \operatorname{tr}\Sigma^{-1} = J(g)$, with equality if and only if $p = g = \mathcal{N}(m,\Sigma)$.
\end{lemma}
\begin{proof}
Let $u(x) := \nabla_x\log p(x) = \nabla_x p(x)/p(x)$. Componentwise integration by parts (boundary terms vanish under finite second moments and finite $J(p)$) yields $\E_p[u(x)] = \int \nabla_x p(x)\,\dd x = 0$ and the score--moment identity
\begin{equation}
\E_p\big[u(x)\,(x-m)^\top\big] = \int \nabla_x p(x)\,(x-m)^\top \dd x = -I_d.
\label{supp:eq:scoremoment}
\end{equation}
For any matrix $A\in\R^{d\times d}$, expanding the nonnegative expectation $\E_p\|u(x) + A(x-m)\|^2 \ge 0$ via Eq.~\eqref{supp:eq:scoremoment} gives
\[
0 \le \E_p\big\|u(x) + A(x-m)\big\|^2 = J(p) - 2\operatorname{tr}A + \operatorname{tr}(A\Sigma A^\top).
\]
Setting the matrix gradient with respect to $A$ to zero ($-2I_d + 2A\Sigma = 0$) uniquely minimizes the right-hand side at $A = \Sigma^{-1}$, yielding $0 \le J(p) - \operatorname{tr}\Sigma^{-1}$. Equality holds iff $\|u(x) + \Sigma^{-1}(x-m)\| = 0$ a.e., which integrates to $p(x) = \mathcal{N}(x; m, \Sigma)$.
\end{proof}

\begin{lemma}[Orthogonal projection identity: excess Fisher $=$ squared score residual]\label{supp:lem:projection}
Let $p$ satisfy the hypotheses of Lemma~\ref{supp:lem:stam}, let $g = \mathcal{N}(m,\Sigma)$ be its moment-matched Gaussian shadow, and let $s_g(x) = -\Sigma^{-1}(x-m)$ be the affine score of $g$. Then:
\begin{enumerate}[label=(\alph*),itemsep=2pt]
\item $s_g$ is the unique orthogonal projection of the true score $u = \nabla_x\log p$ onto the subspace of affine vector fields $\{b + A(x-m) : b\in\R^d, A\in\R^{d\times d}\}$ in the Hilbert space $L^2(p)$;
\item the squared $L^2(p)$ projection residual equals the excess Fisher information:
\begin{equation}
\E_p\big\| u(x) - s_g(x) \big\|^2 \;=\; J(p) - J(g).
\label{supp:eq:relfisher}
\end{equation}
\end{enumerate}
\end{lemma}
\begin{proof}
(a) Minimizing $\Phi(b,A) := \E_p\|u(x) - [b + A(x-m)]\|^2$ over $(b, A)$ via the normal equations gives $b = \E_p[u] = 0$ and, by Eq.~\eqref{supp:eq:scoremoment}, $-I_d = \E_p[u(x)(x-m)^\top] = A\,\E_p[(x-m)(x-m)^\top] = A\Sigma$, so $A = -\Sigma^{-1}$ and the optimal affine map is $s_g(x) = -\Sigma^{-1}(x-m)$.
(b) Expanding $\E_p\|u - s_g\|^2 = J(p) - 2\,\E_p[u^\top s_g] + \E_p\|s_g\|^2$: first, $\E_p\|s_g\|^2 = \E_p[(x-m)^\top\Sigma^{-2}(x-m)] = \operatorname{tr}(\Sigma^{-2}\Sigma) = \operatorname{tr}\Sigma^{-1} = J(g)$; second, by Eq.~\eqref{supp:eq:scoremoment}, $\E_p[u^\top s_g] = -\E_p[u^\top \Sigma^{-1}(x-m)] = -\operatorname{tr}(\Sigma^{-1}\E_p[(x-m)u^\top]) = \operatorname{tr}\Sigma^{-1} = J(g)$. Thus $\E_p\|u-s_g\|^2 = J(p) - 2J(g) + J(g) = J(p) - J(g)$.
\end{proof}

Writing the \emph{score residual} as $\Delta s(x,t) := s(x,t) - s_{g_t}(x)$, Lemma~\ref{supp:lem:projection} expresses $\CF$ directly as the integrated residual energy:
\begin{equation}
\CF = \tfrac12\int_0^1 \beta(t)\; \E_{p_t}\big\|\Delta s(x_t,t)\big\|^2\,\dd t .
\label{supp:eq:cf-residual}
\end{equation}

\subsection{The endpoint-vanishing theorem}\label{supp:toc:endpoint}

\begin{theorem}[Endpoint-vanishing and strict non-Gaussian positivity of $\CF$]\label{supp:thm:onehump}
Assume only that $p_0$ has finite second moments ($\E_{p_0}[\|x_0\|^2] < \infty$). Under the forward process~\eqref{supp:eq:forward}:
\begin{enumerate}[label=(\roman*),itemsep=2pt]
\item \emph{Perfect order:} If $x_0 = c$ a.s.\ ($p_0 = \delta_c$, the fully regular crystal limit), then $\CF = 0$.
\item \emph{Perfect randomness:} If $x_0 \sim \mathcal{N}(0, I_d)$ (maximum entropy at fixed covariance), then $\CF = 0$; more generally, $\CF = 0$ for any Gaussian law $\mathcal{N}(m_0,\Sigma_0)$, including degenerate $\Sigma_0 \succeq 0$.
\item \emph{Nonnegativity and strict positivity:} $\CF \ge 0$ always, and $\CF > 0$ strictly whenever $p_0$ is non-Gaussian (allowing $\CF = +\infty$ for manifold-supported laws; cf.\ Remark~\ref{supp:rem:manifold}).
\end{enumerate}
These properties provide the endpoint and positivity conditions underlying the characteristic \emph{one-humped phenomenology} of complexity, rather than a theorem of unique unimodality along an arbitrary one-parameter family of probability laws.
\end{theorem}
\begin{proof}
For every interior time $t \in (0,1)$, $\sigma_t^2 > 0$, so $p_t$ is smooth with finite $J(p_t) \le d/\sigma_t^2$ (Lemma~\ref{supp:lem:smoothing}) and strictly positive-definite covariance $\Sigma_t = \alpha_t^2\Sigma_0 + \sigma_t^2 I_d \succeq \sigma_t^2 I_d \succ 0$; hence Lemmas~\ref{supp:lem:stam} and \ref{supp:lem:projection} apply at every $t \in (0,1)$. The single boundary point $t=0$ has measure zero and does not affect the integral.

(i) Applying the transition kernel~\eqref{supp:eq:kernel} to $p_0 = \delta_c$ yields $p_t = \mathcal{N}(\alpha_t c, \sigma_t^2 I_d)$ for every $t > 0$, which equals its own Gaussian shadow $g_t$; by Lemma~\ref{supp:lem:projection}, $\E_{p_t}\|\Delta s\|^2 = 0$ identically on $(0,1]$.

(ii) For $x_0 \sim \mathcal{N}(m_0, \Sigma_0)$ with any $\Sigma_0 \succeq 0$, affinity of $x_t = \alpha_t x_0 + \sigma_t\varepsilon$ gives $p_t = \mathcal{N}(\alpha_t m_0, \alpha_t^2\Sigma_0 + \sigma_t^2 I_d) = g_t$ for all $t \in (0,1]$, so $\E_{p_t}\|\Delta s\|^2 = 0$ on $(0,1]$ and $\CF = 0$.

(iii) Nonnegativity $\CF \ge 0$ is immediate from Eq.~\eqref{supp:eq:cf-residual}. To prove strict positivity when $p_0$ is non-Gaussian, fix any interior time $t \in (0,1)$, so both $\alpha_t > 0$ and $\sigma_t > 0$. Suppose toward a contradiction that $p_t$ were multivariate Gaussian. Then for every direction vector $u \in \R^d$, the scalar projection
\[
\langle u, x_t\rangle \;=\; \alpha_t\,\langle u, x_0\rangle \;+\; \sigma_t\,\langle u, \varepsilon\rangle
\]
is a univariate Gaussian random variable equal to the sum of two \emph{independent} random variables, the second of which ($\sigma_t\langle u, \varepsilon\rangle \sim \mathcal{N}(0, \sigma_t^2\|u\|^2)$) is Gaussian. By Cram\'er's decomposition theorem~\cite{Cramer1936} (a sum of independent random variables is Gaussian only if each summand is Gaussian), $\alpha_t\langle u, x_0\rangle$---and since $\alpha_t > 0$, $\langle u, x_0\rangle$ itself---must be univariate Gaussian with mean $u^\top m_0$ and variance $u^\top\Sigma_0 u$ for \emph{every} $u \in \R^d$. Evaluating the characteristic function of $x_0$ at any frequency vector $u \in \R^d$ therefore gives
\[
\varphi_{x_0}(u) := \E\!\left[e^{i\langle u, x_0\rangle}\right] = \exp\!\left(i u^\top m_0 - \tfrac{1}{2} u^\top\Sigma_0 u\right) \qquad \forall\,u \in \R^d.
\]
By Fourier inversion (uniqueness of characteristic functions), $x_0 \sim \mathcal{N}(m_0, \Sigma_0)$ is multivariate Gaussian, contradicting our assumption that $p_0$ is non-Gaussian. Consequently, $p_t$ is strictly non-Gaussian at \emph{every} $t \in (0,1)$. By the equality condition of Lemma~\ref{supp:lem:stam}, $J(p_t) - J(g_t) > 0$ for all $t \in (0,1)$, and continuity on $(0,1)$ implies $\CF > 0$.
\end{proof}

\begin{corollary}[Endpoint behavior of per-sample companions]\label{supp:cor:companions}
In cases (i) and (ii) of Theorem~\ref{supp:thm:onehump}, the score $s(x,t) = s_{g_t}(x) = -\Sigma_t^{-1}(x - m_t)$ is strictly affine in $x$, so the probability-flow ODE~\eqref{supp:eq:pfode} is linear, $v(x,t) - v_g(x,t) \equiv 0$, $\tilde{c}_F(x_0) \equiv 0$ for every $x_0$, $\mathcal{C}_{\mathrm{path}}$ attains its affine-transport baseline, and $\mathcal{C}_{\mathrm{NFE}} = O(1)$.
\end{corollary}

\section{The Unification Identity, Scale Density \texorpdfstring{$c(\gamma)$}{c(gamma)}, and Manifold Codimension}\label{supp:sec:unification}

We now prove that the canonical complexity functional $\CF$ is an exact integral transform of the regularity spectrum $\rho(\gamma)$ and collapses in the full-band limit to the classical negentropy $\KL{p_0}{g_0}$. Let $g_0 = \mathcal{N}(m_0, \Sigma_0)$ be the Gaussian shadow of $p_0$, with eigenvalues $\{\lambda_i\}_{i=1}^d$ of $\Sigma_0$ and closed-form MMSE profile $\mmse_g(\gamma) = \sum_{i=1}^d \lambda_i/(1 + \gamma\lambda_i)$.

\begin{theorem}[Denoising-advantage / unification identity]\label{supp:thm:advantage}
For an idealized complete-noising schedule spanning the full SNR range $(\gamma(1), \gamma(0)) = (0, \infty)$ (or its limiting extension),
\begin{equation}
\CF
\;=\; \tfrac{1}{2}\int_0^\infty \big[\,\mmse_g(\gamma) - \mmse_p(\gamma)\,\big]\,\dd\gamma
\;=\; \KL{p_0}{g_0}.
\label{supp:eq:advantage}
\end{equation}
When $p_0$ has a nonsingular covariance and finite differential entropy, $\KL{p_0}{g_0}=h(g_0)-h(p_0)$. The entropy difference is not meaningful for singular laws such as point masses, although the extended relative-entropy expression remains meaningful. Moreover, $\CF$ is invariant under any invertible affine transformation $\tilde{x}_0 = A x_0 + b$ ($\det A \neq 0$): $\CF(\tilde{p}_0) = \CF(p_0)$.
\end{theorem}
\begin{proof}
\emph{Step 1 (Integrand conversion via MMSE--Fisher).} Because $g_t = \mathcal{D}_{0\to t}[g_0]$ is the exact time-$t$ diffusion of $g_0$, Lemma~\ref{supp:lem:mmsefisher} applies to both $p_t$ and $g_t$:
\[
J(p_t) - J(g_t)
= \frac{1}{\sigma_t^2}\Big[\Big(d - \tfrac{\alpha_t^2}{\sigma_t^2}\mmse_p(t)\Big) - \Big(d - \tfrac{\alpha_t^2}{\sigma_t^2}\mmse_g(t)\Big)\Big]
= \frac{\alpha_t^2}{\sigma_t^4}\,\big[\mmse_g(t) - \mmse_p(t)\big].
\]
\emph{Step 2 (Change of clock to $\gamma$).} Substituting Eq.~\eqref{supp:eq:clock}, $\beta(t)\frac{\alpha_t^2}{\sigma_t^4}\,\dd t = -\dd\gamma$, into Eq.~\eqref{supp:eq:cf} gives
\[
\CF = \tfrac12\int_0^1 \beta(t)\,\frac{\alpha_t^2}{\sigma_t^4}\big[\mmse_g(t) - \mmse_p(t)\big]\,\dd t
= \tfrac12\int_{\gamma(1)}^{\gamma(0)} \big[\mmse_g(\gamma) - \mmse_p(\gamma)\big]\,\dd\gamma .
\]
\emph{Step 3 (I--MMSE and the high-SNR relative-entropy limit).} By Definition~\ref{supp:def:spectrum} applied to $p_0$ and $g_0$ on $[0,\Gamma]$, the I--MMSE theorem gives
\[
\tfrac12\int_0^\Gamma [\mmse_g(\gamma)-\mmse_p(\gamma)]\,\dd\gamma
=I_g(\Gamma)-I_p(\Gamma),
\]
since $I_p(0)=I_g(0)=0$. The two output laws of the AWGN channel at SNR $\Gamma$ share the same first and second moments. The Gaussian-channel output $g_{y_\Gamma}$ is consequently the moment-matched Gaussian shadow of $p_{y_\Gamma}$, and hence
\[
I_g(\Gamma)-I_p(\Gamma)
=h(g_{y_\Gamma})-h(p_{y_\Gamma})
=\KL{p_{y_\Gamma}}{g_{y_\Gamma}}.
\]
After the invertible rescaling $y_\Gamma\mapsto y_\Gamma/\sqrt{\Gamma}$, these are the laws of $x_0+\varepsilon/\sqrt{\Gamma}$ and $z_0+\varepsilon/\sqrt{\Gamma}$, respectively, where $z_0\sim g_0$. Both converge weakly to their initial laws as $\Gamma\to\infty$. Data processing for the shared Gaussian channel gives
$\KL{p_{y_\Gamma}}{g_{y_\Gamma}}\le\KL{p_0}{g_0}$; joint lower semicontinuity of relative entropy under weak convergence gives
$\KL{p_0}{g_0}\le\liminf_{\Gamma\to\infty}\KL{p_{y_\Gamma}}{g_{y_\Gamma}}$.
Therefore the limit is exactly $\KL{p_0}{g_0}$, allowing $+\infty$ for singular non-Gaussian laws. If $p_0$ has a nonsingular covariance and finite differential entropy, then $\log g_0(x)$ is a quadratic polynomial in $x$, and $p_0$ and $g_0$ share identical mean $m_0$ and covariance $\Sigma_0$. Hence
\[
\E_{p_0}[\log g_0]=\E_{g_0}[\log g_0]=-h(g_0),
\]
and consequently $\KL{p_0}{g_0}=h(g_0)-h(p_0)$. For point masses or other singular laws, the relative-entropy formulation is the appropriate one.
\end{proof}

\begin{corollary}[Band-limited complexity and the scale-resolved complexity density $c(\gamma)$]\label{supp:cor:band}
For any realizable schedule spanning $[\gamma_{\min}, \gamma_{\max}]$, the band-limited complexity is
\begin{equation}
\CF[\gamma_{\min},\gamma_{\max}] = \int_{\gamma_{\min}}^{\gamma_{\max}} c(\gamma)\,\dd\gamma,
\qquad
c(\gamma) := \tfrac12\big[\mmse_g(\gamma) - \mmse_p(\gamma)\big] = \rho_g(\gamma) - \rho_p(\gamma) \ge 0,
\end{equation}
where $c(\gamma) \ge 0$ is the \emph{scale-resolved complexity density}, localizing complexity on the resolution axis $\gamma$ just as $\rho_p(\gamma)$ localizes regularity.
\end{corollary}

\begin{remark}[Manifold-supported data: UV divergence as codimension extraction]\label{supp:rem:manifold}
If $p_0$ has a sufficiently regular smooth density on a $d_{\mathrm{int}}$-dimensional submanifold $\mathcal{M} \subset \R^d$ ($d_{\mathrm{int}} < d$), with appropriate integrability and nondegenerate ambient covariance $\Sigma_0 \succ 0$, then $p_0$ has no ambient density and $\KL{p_0}{g_0} = +\infty$. The scale-resolved density $c(\gamma)$ diagnoses this constructively: at high SNR ($\gamma \gg 1$), $\mmse_g(\gamma) = \sum_{i=1}^d \lambda_i/(1+\gamma\lambda_i) = d/\gamma - \operatorname{tr}(\Sigma_0^{-1})/\gamma^2 + O(\gamma^{-3})$. Meanwhile, at any $x_0 \in \mathcal{M}$, decomposing $\R^d = T_{x_0}\mathcal{M} \oplus N_{x_0}\mathcal{M}$ splits the noise $\varepsilon = \varepsilon_\parallel + \varepsilon_\perp$ into $d_{\mathrm{int}}$ tangent directions ($\E\|\varepsilon_\parallel\|^2 = d_{\mathrm{int}}$) and $d - d_{\mathrm{int}}$ normal directions ($\E\|\varepsilon_\perp\|^2 = d - d_{\mathrm{int}}$). Under sufficient smoothness and integrability conditions on the manifold-supported law, the optimal denoiser suppresses normal fluctuations while retaining tangent uncertainty, giving $\mmse_p(\gamma) = d_{\mathrm{int}}/\gamma + O(\gamma^{-2})$ when the second-order high-SNR expansion is valid. Subtracting gives
\begin{equation}
c(\gamma) = \frac{d - d_{\mathrm{int}}}{2\,\gamma} + O\!\left(\frac{1}{\gamma^2}\right)
\quad\Longrightarrow\quad
\CF[\gamma_{\min}, \gamma_{\max}] = \frac{d - d_{\mathrm{int}}}{2}\,\log\gamma_{\max} + O(1) \qquad (\gamma_{\max} \to \infty).
\end{equation}
For such regular manifold-supported laws, the asymptotic log-slope of $\CF[\gamma_{\min}, \gamma_{\max}]$ equals half the manifold codimension $(d - d_{\mathrm{int}})/2$ (cf.\ Refs.~\cite{Stanczuk2022,Stanczuk2024}), while the $O(1)$ intercept after subtracting the log-slope isolates the finite on-manifold structural complexity.
\end{remark}

\begin{remark}[What the unification identity validates and what it redirects]\label{supp:rem:honest}
Theorem~\ref{supp:thm:advantage} shows that the ensemble scalar $\CF$ equals classical negentropy $\KL{p_0}{g_0}$~\cite{Comon1994}, assembling the information--estimation relations of Guo, Shamai, and Verd\'u~\cite{Guo2005} and Verd\'u~\cite{Verdu2010} and the Gaussian-vs-data MMSE gap used by Kong, Brekelmans, and Ver Steeg~\cite{Kong2023} for diffusion likelihood decomposition. This identity cuts both ways. As \emph{validation}, a trajectory-defined effort functional collapsing to a closed-form state function of the endpoints is precisely what a fundamental theorem of calculus should do. As \emph{redirection}, it proves that any single ensemble scalar integrates away scale and spatial localization. The genuinely new deliverables of the calculus are (a) the scale-resolved density $c(\gamma)$ and its band integrals (Corollary~\ref{supp:cor:band} and Remark~\ref{supp:rem:manifold}), (b) the per-sample fields and flow-effort representations of \S\ref{supp:sec:persample}, (c) the path-curvature functionals $\mathcal{C}_{\mathrm{path}}, \mathcal{C}_{\mathrm{NFE}}$, and (d) the Pythagorean baseline filtration of \S\ref{supp:sec:baselines}.
\end{remark}

\section{Per-Sample Decompositions and Excess Reconstruction Velocity}\label{supp:sec:persample}

On distributions with densities and well-defined pointwise likelihoods, Theorem~\ref{supp:thm:flow} and Lemma~\ref{supp:lem:projection} yield two exact per-sample decompositions of $\CF$ with complementary statistical and physical properties, together with an exact representation of per-sample complexity as excess reconstruction velocity.

\begin{proposition}[Compression view: signed bits-saved decomposition $c_{\mathrm{KL}}(x_0)$]\label{supp:prop:codediff}
Define the pointwise log-likelihood difference between the structured flow model~\eqref{supp:eq:nll} and the Gaussian shadow $g_0$:
\begin{equation}
c_{\mathrm{KL}}(x_0) := \log p_0(x_0) - \log g_0(x_0) = d\ln 2\;\big[\code_{g}(x_0) - \code_{p}(x_0)\big].
\end{equation}
Then $\E_{p_0}[c_{\mathrm{KL}}(x_0)] = \KL{p_0}{g_0} = \CF$. Note that $c_{\mathrm{KL}}(x_0)$ is \emph{signed}: it is positive where $p_0(x_0) > g_0(x_0)$ (inside dense modes) and negative where $p_0(x_0) < g_0(x_0)$ (in low-density valleys where the Gaussian code locally suffices).
\end{proposition}

\begin{proposition}[Field view: nonnegative score-residual decomposition $\tilde{c}_F(x_0)$]\label{supp:prop:scoredecomp}
With $\Delta s(x,t) = s(x,t) - s_{g_t}(x)$, define the per-sample score-residual functional integrated over the sample's forward \emph{noising cone} $x_t \sim q(\cdot \mid x_0) = \mathcal{N}(\alpha_t x_0, \sigma_t^2 I_d)$:
\begin{equation}
\tilde{c}_F(x_0) \;:=\; \tfrac12\int_0^1 \beta(t)\;\E_{x_t\sim q(\cdot\mid x_0)}\big\|\Delta s(x_t,t)\big\|^2\,\dd t
\;=\; \tfrac12\int_0^\infty \frac{1}{\gamma(1+\gamma)}\;\E_{x_t\mid x_0}\big\|\Delta s(x_t,t)\big\|^2_{\snr=\gamma}\,\dd\gamma \;\ge\; 0,
\label{supp:eq:ctilde}
\end{equation}
where the $\gamma$-integral uses the exact VP clock Jacobian~\eqref{supp:eq:clock}, $\beta(t)\,\dd t = -\dd\gamma/[\gamma(1+\gamma)]$. Then $\tilde{c}_F(x_0) \ge 0$ for every $x_0 \in \R^d$, and by Fubini's theorem and the tower property $\E_{p_0}[\E_{x_t\mid x_0}\|\Delta s\|^2] = \E_{p_t}\|\Delta s\|^2$, its ensemble mean is $\E_{p_0}[\tilde{c}_F(x_0)] = \CF$.
\end{proposition}

Because $q(x_t \mid x_0)$ is known in closed form, $\tilde{c}_F(x_0)$ is directly estimable per sample by Monte Carlo over $(t, \varepsilon)$ without ODE integration, and its unintegrated time slice $\tilde{c}_F(x_0; t) := \frac{1}{2}\beta(t)\E_{x_t\mid x_0}\|\Delta s(x_t,t)\|^2$ provides a \emph{jointly sample- and scale-resolved} complexity profile. The zero-mean difference $\delta c(x_0) := c_{\mathrm{KL}}(x_0) - \tilde{c}_F(x_0)$ ($\E_{p_0}[\delta c] = 0$) defines the \emph{complexity fluctuation field} contrasting local compression gain against local reconstruction field effort.

\begin{proposition}[Per-sample complexity as excess reconstruction flow velocity]\label{supp:prop:flowdev}
Let $v(x,t) = -\frac{1}{2}\beta(t)[x + s(x,t)]$ be the true probability-flow velocity~\eqref{supp:eq:pfode} and $v_g(x,t) = -\frac{1}{2}\beta(t)[x + s_{g_t}(x)]$ be the affine velocity field reconstructing the Gaussian shadow $g_t$. Then $v(x,t) - v_g(x,t) = -\frac{1}{2}\beta(t)\,\Delta s(x,t)$, and
\begin{equation}
\tilde{c}_F(x_0) \;=\; \int_0^1 \frac{2}{\beta(t)}\;\E_{x_t\sim q(\cdot\mid x_0)}\big\| v(x_t,t) - v_g(x_t,t) \big\|^2\,\dd t .
\label{supp:eq:floweffort}
\end{equation}
Per-sample complexity is \emph{identically} the integrated squared excess velocity of the true reconstruction flow over affine transport, averaged across the sample's noising cone.
\end{proposition}
\begin{proof}
Since $\|v - v_g\|^2 = \frac{1}{4}\beta(t)^2\|\Delta s\|^2$, multiplying by $2/\beta(t)$ gives $\frac{2}{\beta(t)}\|v - v_g\|^2 = \frac{1}{2}\beta(t)\|\Delta s\|^2$, the integrand of Eq.~\eqref{supp:eq:ctilde}.
\end{proof}

\begin{conjecture}[Path acceleration agreement in the Edgeworth regime]\label{supp:conj:curvature}
Whereas $\tilde{c}_F(x_0)$ integrates the velocity deviation $\|v - v_g\|^2$ over the stochastic noising cone, the companion functional $\mathcal{C}_{\mathrm{path}}(x_0) = \int_0^1 \|\ddot{x}_t\|\,\dd t$ integrates the convective acceleration $\ddot{x}_t = (\partial_t + v\cdot\nabla_x)v(x_t,t)$ along the deterministic trajectory $x_t = \Phi_{0\to t}(x_0)$. Substituting $v = v_g - \frac{1}{2}\beta\Delta s$ yields excess acceleration terms linear in $\Delta s$ plus spatial-gradient couplings $(\Delta s\cdot\nabla_x)v_g$ and $(\Delta s\cdot\nabla_x)\Delta s$. For near-Gaussian distributions in the Edgeworth regime (small cumulant perturbations $\kappa_3, \kappa_4$), we conjecture that the excess squared acceleration agrees with $\tilde{c}_F$ at leading quadratic order in $(\kappa_3, \kappa_4)$, diverging first at the next order where trajectory curvature becomes sensitive to the spatial arrangement ($\nabla_x \Delta s$) of the score residual.
\end{conjecture}

\section{Worked Example: Symmetric Bimodal Gaussian Mixture (Verified End-to-End)}\label{supp:sec:mixture}

Consider the symmetric two-component Gaussian mixture in $d=1$:
\begin{equation}
p_0(x_0) = \tfrac12\,\mathcal{N}(x_0;\ -\mu, s^2) + \tfrac12\,\mathcal{N}(x_0;\ +\mu, s^2), \qquad \mu > 0,\;\; s > 0,
\end{equation}
with mean $m_0 = 0$, variance $\Sigma_0 = \mu^2 + s^2$, and Gaussian shadow $g_0 = \mathcal{N}(0, \Sigma_0)$.

\paragraph{Diffused mixture and score.} Under the forward channel~\eqref{supp:eq:kernel}, each component $\mathcal{N}(\pm\mu, s^2)$ maps to $\mathcal{N}(\pm m_t, v_t)$, so $p_t$ remains a symmetric mixture:
\[
p_t(x) = \tfrac12\,\mathcal{N}(x;\ -m_t, v_t) + \tfrac12\,\mathcal{N}(x;\ +m_t, v_t),
\qquad m_t = \alpha_t\mu,\quad v_t = \alpha_t^2 s^2 + \sigma_t^2,
\]
with Gaussian shadow $g_t = \mathcal{N}(0, \Sigma_t)$ where $\Sigma_t = v_t + m_t^2 = \alpha_t^2\Sigma_0 + \sigma_t^2$. Factoring $\frac{1}{\sqrt{2\pi v_t}}\exp(-\frac{x^2+m_t^2}{2v_t})$ from $p_t(x)$ leaves $\frac{1}{2}(e^{-m_t x/v_t} + e^{+m_t x/v_t}) = \cosh(m_t x/v_t)$, yielding in closed form:
\begin{align}
\log p_t(x) &= -\frac{x^2 + m_t^2}{2v_t} + \log\cosh\!\Big(\frac{m_t x}{v_t}\Big) - \tfrac12\log(2\pi v_t),
\qquad
s(x,t) = -\frac{x}{v_t} + \frac{m_t}{v_t}\tanh\!\Big(\frac{m_t x}{v_t}\Big),\\
J(p_t) &= -\E_{p_t}\big[\partial_x s(x,t)\big] = \frac{1}{v_t} - \frac{m_t^2}{v_t^2}\,\E_{p_t}\Big[\mathrm{sech}^2\!\Big(\frac{m_t x}{v_t}\Big)\Big],
\qquad
J(g_t) = \frac{1}{\Sigma_t}.
\end{align}
Subtracting the shadow score $s_{g_t}(x) = -x/\Sigma_t$ and using $\frac{1}{v_t} - \frac{1}{\Sigma_t} = \frac{\Sigma_t - v_t}{v_t\Sigma_t} = \frac{m_t^2}{v_t\Sigma_t}$ gives the exact score residual:
\begin{equation}
\Delta s(x,t) = s(x,t) - s_{g_t}(x) = -\,x\,\frac{m_t^2}{v_t\,\Sigma_t} \;+\; \frac{m_t}{v_t}\tanh\!\Big(\frac{m_t x}{v_t}\Big).
\end{equation}

\paragraph{Exact MMSE decomposition and posterior mode indecision.} Substituting $J(p_t)$ into Lemma~\ref{supp:lem:mmsefisher}, $\mmse_p(t) = \frac{\sigma_t^2}{\alpha_t^2}[1 - \sigma_t^2 J(p_t)]$, and using $1 - \sigma_t^2/v_t = \alpha_t^2 s^2/v_t$ and $m_t^2 = \alpha_t^2\mu^2$ yields the exact split:
\begin{equation}
\mmse_p(t)
= \underbrace{\frac{\sigma_t^2\, s^2}{v_t}}_{\text{within-mode error}}
\;+\;
\underbrace{\frac{\sigma_t^4\,\mu^2}{v_t^2}\,\E_{p_t}\big[\mathrm{sech}^2(m_t x/v_t)\big]}_{\text{mode-identification error}},
\qquad
\mmse_g(t) = \frac{\Sigma_0\,\sigma_t^2}{\alpha_t^2\Sigma_0 + \sigma_t^2}.
\label{supp:eq:mmsedecomp}
\end{equation}
The first term is the exact MMSE of a single Gaussian component of variance $s^2$; the second is the error incurred by not knowing the latent binary mode label $Z \in \{-1, +1\}$ ($x_0 \mid Z \sim \mathcal{N}(Z\mu, s^2)$). Indeed, by Bayes' rule, $p(Z{=}{\pm 1} \mid x_t=x) = \frac{1}{2}[1 \pm \tanh(m_t x/v_t)]$, so the weight $\operatorname{sech}^2(m_t x/v_t)$ is literally the posterior Bernoulli variance of $Z$:
\[
\mathrm{Var}(Z \mid x_t = x) = 4\,p(Z{=}{+}1 \mid x)\,p(Z{=}{-}1 \mid x) = 1 - \tanh^2\!\Big(\frac{m_t x}{v_t}\Big) = \mathrm{sech}^2\!\Big(\frac{m_t x}{v_t}\Big).
\]

\paragraph{Scale localization, crossover $\gamma_\ast$, and high-SNR $\gamma^{-2}$ tail.} In the $\gamma$-clock, the dimensionless mode-resolvability ratio is
\[
\kappa(\gamma) := \frac{m_t^2}{v_t} = \frac{\mu^2\gamma}{1 + s^2\gamma},
\qquad
\kappa(\gamma_\ast) = 1 \;\;\Longleftrightarrow\;\; \gamma_\ast = \frac{1}{\mu^2 - s^2} \quad (\mu > s).
\]
The complexity density $c(\gamma) = \frac{1}{2}[\mmse_g(\gamma) - \mmse_p(\gamma)]$ rises from $0$ at small $\gamma$ (modes merged) through a localized peak near $\gamma_\ast$ (where the denoiser resolves the bimodal split). At high SNR ($\gamma \to \infty$), expanding $\mmse_g(\gamma) = \Sigma_0/(1+\gamma\Sigma_0) = \gamma^{-1} - \Sigma_0^{-1}\gamma^{-2} + O(\gamma^{-3})$ and $\mmse_p(\gamma) = s^2/(1+\gamma s^2) + O(e^{-\mu^2/(2s^2)}\gamma^{-2}) = \gamma^{-1} - s^{-2}\gamma^{-2} + O(\gamma^{-3})$ cancels the leading $\gamma^{-1}$ terms (confirming zero manifold codimension, $d_{\mathrm{int}} = d = 1$) and leaves the integrable power-law tail:
\begin{equation}
c(\gamma) \;=\; \frac{1}{2}\Big(\frac{1}{s^2} - \frac{1}{\Sigma_0}\Big)\gamma^{-2} + O(\gamma^{-3}) \;=\; \frac{\mu^2}{2\,s^2\,(s^2+\mu^2)}\;\gamma^{-2} + O(\gamma^{-3}).
\end{equation}
In the well-separated limit $\mu \gg s$, $h(p_0) \approx \frac{1}{2}\log(2\pi e s^2) + \log 2$ and $h(g_0) = \frac{1}{2}\log(2\pi e(\mu^2+s^2))$ give $\CF \approx \frac{1}{2}\log(1 + \mu^2/s^2) - \log 2$.

\paragraph{End-to-end numerical verification.} Table~\ref{supp:tab:mixture_checks} reports high-order Gauss--Hermite quadrature and Monte Carlo checks for $(\mu,s) = (3, 0.5)$ (well-separated, $\gamma_\ast = 0.1143$) and $(\mu,s) = (1, 0.8)$ (weakly separated, $\gamma_\ast = 2.7778$).

\begin{table}[h]
\centering
\footnotesize
\caption{End-to-end numerical verification of the calculus identities on the symmetric bimodal Gaussian mixture.}
\label{supp:tab:mixture_checks}
\resizebox{\textwidth}{!}{%
\begin{tabular}{@{}llll@{}}
\toprule
Identity checked & Quantities compared & $(\mu,s)=(3,0.5)$ & $(\mu,s)=(1,0.8)$\\
\midrule
Unification identity (Thm.~\ref{supp:thm:advantage}) & $\tfrac12\!\int_0^\infty(\mmse_g{-}\mmse_p)\,\dd\gamma$ vs.\ $\KL{p_0}{g_0}$ & $1.112312$ vs.\ $1.112312$ & $0.028797$ vs.\ $0.028797$\\
Projection identity (Lem.~\ref{supp:lem:projection}) & $\E_{p_t}\|\Delta s\|^2$ vs.\ $J(p_t)-J(g_t)$ across $\gamma$ & rel.\ err.\ $\le 10^{-8}$ & rel.\ err.\ $\le 10^{-9}$\\
Residual route to $\CF$ (Eq.~\eqref{supp:eq:cf-residual}) & $\tfrac12\!\int_0^\infty \frac{\E\|\Delta s\|^2}{\gamma(1+\gamma)}\,\dd\gamma$ vs.\ $\KL{p_0}{g_0}$ & rel.\ err.\ $2\times10^{-8}$ & rel.\ err.\ $4\times10^{-8}$\\
Per-sample mean (Prop.~\ref{supp:prop:scoredecomp}) & $\E_{p_0}[\tilde c_F(x_0)]$ vs.\ $\CF$ & rel.\ err.\ $1\times10^{-4}$ & rel.\ err.\ $5\times10^{-3}$\\
MMSE closed form (Lem.~\ref{supp:lem:mmsefisher}) & Eq.~\eqref{supp:eq:mmsedecomp} vs.\ Monte Carlo posterior mean & rel.\ err.\ $\sim 2\times10^{-3}$ (MC) & rel.\ err.\ $\sim 10^{-3}$ (MC)\\
\bottomrule

\end{tabular}%
}

\end{table}

\begin{figure}[h]
\centering
\includegraphics[width=\textwidth]{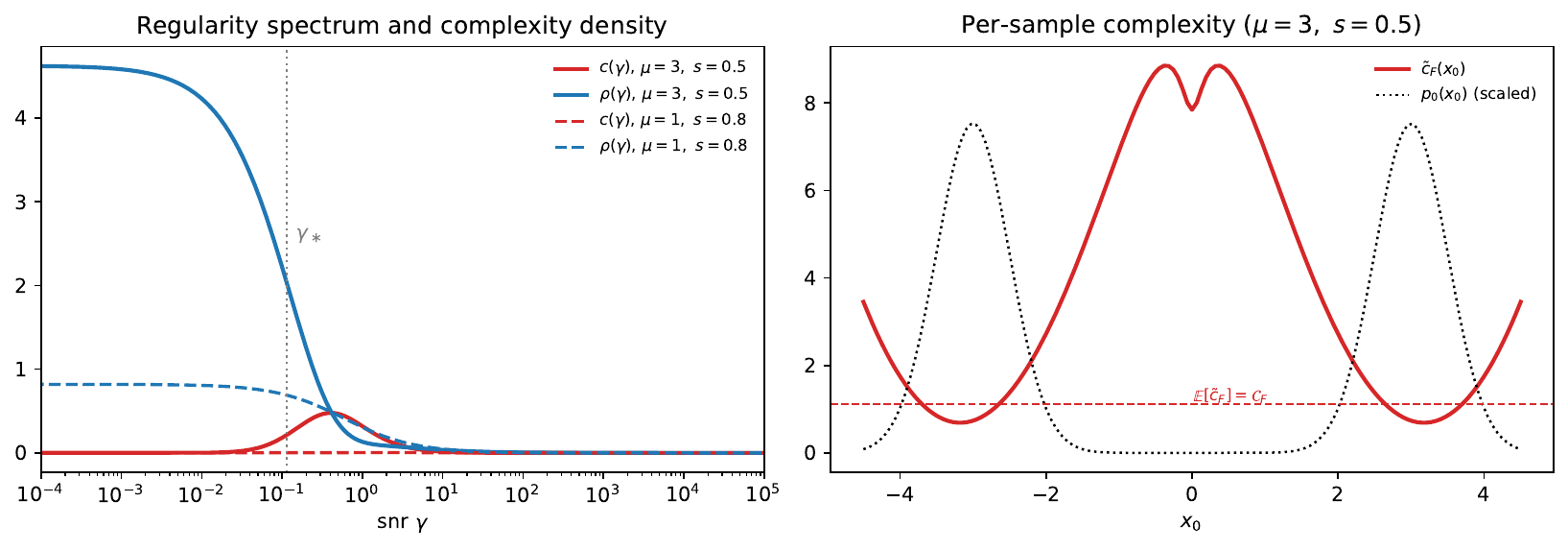}
\caption{\textbf{The calculus on the symmetric Gaussian mixture.}
\emph{Left:} Regularity spectrum $\rho(\gamma)$ (blue) and complexity density $c(\gamma)$ (red) for well-separated ($\mu{=}3,s{=}0.5$, solid) and weakly separated ($\mu{=}1,s{=}0.8$, dashed) mixtures. \emph{Right:} Per-sample complexity $\tilde c_F(x_0)$ (red) against the scaled data density $p_0(x_0)$ (dotted), recovering $\E_{p_0}[\tilde{c}_F] = \CF$ (dashed horizontal line).}
\label{supp:fig:mixture_supp}
\end{figure}

\section{The Pythagorean Baseline Hierarchy: Structure by Orders}\label{supp:sec:baselines}

Because Definition~\ref{supp:def:cf} benchmarks against the full-covariance Gaussian shadow $g^{(1)} := g_0 = \mathcal{N}(m_0, \Sigma_0)$, ``structure'' in $\CF$ means \emph{non-Gaussian structure beyond second-order statistics}, and correlated Gaussian processes score $\CF = 0$. When second-order correlations themselves are of interest, the calculus embeds $\CF$ into a nested hierarchy of baseline families $\mathcal{G}_0 \subset \mathcal{G}_1 \subset \mathcal{G}_2$, where $\mathcal{G}_0 = \{\mathcal{N}(m, \tau^2 I_d)\}$ is the isotropic Gaussian family, $\mathcal{G}_1 = \{\mathcal{N}(m, \Sigma)\}$ is the full-covariance Gaussian family, and $\mathcal{G}_2$ is any richer parametric or learned reference class.

\begin{proposition}[Pythagorean decomposition of structure across baselines]\label{supp:prop:pythagoras}
Let $g^{(1)} = \mathcal{N}(m_0, \Sigma_0)$ (where $\Sigma_0 \succ 0$ has eigenvalues $\lambda_1, \dots, \lambda_d > 0$) and let $g^{(0)} = \mathcal{N}(m_0, \tau^2 I_d)$ be the moment-matched isotropic Gaussian with matched average variance $\tau^2 := \operatorname{tr}\Sigma_0 / d = \frac{1}{d}\sum_{i=1}^d \lambda_i$. Then
\begin{equation}
\underbrace{\KL{p_0}{g^{(0)}}}_{\text{total structure beyond }\mathcal{G}_0}
= \underbrace{\KL{p_0}{g^{(1)}}}_{\text{non-Gaussian structure } (=\,\CF)}
\;+\; \underbrace{\KL{g^{(1)}}{g^{(0)}}}_{\text{correlation structure}},
\label{supp:eq:pythag_supp}
\end{equation}
where the second-order correlation/anisotropy structure has the exact closed form and scale-resolved density
\begin{equation}
\begin{gathered}
\KL{g^{(1)}}{g^{(0)}} = \tfrac12\big[\,d\log\tau^2 - \log\det\Sigma_0\,\big] = \int_0^\infty c_{\mathrm{corr}}(\gamma)\,\dd\gamma \ge 0,
\\
c_{\mathrm{corr}}(\gamma) := \frac{1}{2}\sum_{i=1}^d \left(\frac{\tau^2}{1+\gamma\tau^2} - \frac{\lambda_i}{1+\gamma\lambda_i}\right) \ge 0,
\end{gathered}
\label{supp:eq:klcorr}
\end{equation}
vanishing if and only if $\lambda_1 = \dots = \lambda_d = \tau^2$ ($\Sigma_0 = \tau^2 I_d$).
\end{proposition}
\begin{proof}
Because $\log[g^{(1)}(x)/g^{(0)}(x)]$ is a quadratic function of $x$ and $p_0, g^{(1)}$ share identical first and second moments $(m_0, \Sigma_0)$, $\E_{p_0}[\log(g^{(1)}/g^{(0)})] = \E_{g^{(1)}}[\log(g^{(1)}/g^{(0)})] = \KL{g^{(1)}}{g^{(0)}}$, which proves Eq.~\eqref{supp:eq:pythag_supp}. Evaluating $h(g^{(0)}) - h(g^{(1)})$ gives $\frac{1}{2}[d\log\tau^2 - \log\det\Sigma_0] = \frac{d}{2}\log[\frac{1}{d}\sum_i \lambda_i / (\prod_i \lambda_i)^{1/d}] \ge 0$ by the AM--GM inequality. Applying I--MMSE to $g^{(0)}$ and $g^{(1)}$ yields $c_{\mathrm{corr}}(\gamma) = \frac{1}{2}[\mmse_{g^{(0)}}(\gamma) - \mmse_{g^{(1)}}(\gamma)]$, which is nonnegative at every $\gamma > 0$ by Jensen's inequality applied to the concave function $\lambda \mapsto \lambda/(1+\gamma\lambda)$.
\end{proof}

\section{Derived Operations: Why It Is a Calculus}\label{supp:sec:operations}

Compositions of the dissolution arm $\mathcal{D}$ and reconstruction arm $\mathcal{R}$ generate three derived operators:
\begin{enumerate}[label=(\alph*),itemsep=2pt]
\item \emph{Band-limited definite integrals:} $R[\gamma_1, \gamma_2] = \int_{\gamma_1}^{\gamma_2} \rho(\gamma)\,\dd\gamma$ and $\CF[\gamma_1, \gamma_2] = \int_{\gamma_1}^{\gamma_2} c(\gamma)\,\dd\gamma$ attribute exact nats of regularity and complexity to specific resolution bands $[\gamma_1, \gamma_2]$.
\item \emph{Roundtrip scale-space projectors:} $\Pi_t := \mathcal{R}_{t\to 0}\circ\mathcal{D}_{0\to t}$ dissolves a datum $x_0$ to scale $t$ and reconstructs it back to $t=0$, defining a learned nonlinear scale-space with $\Pi_0 = \mathrm{id}$ and $\Pi_1 =$ full resampling. The distortion curve $\|x_0 - \Pi_t(x_0)\|$ identifies scale-$t$-persistent features versus fragile detail.
\item \emph{Cross-model transport:} Given two trained score models $A$ and $B$, the composition $T_{A\to B} := \Phi^{(B)}_{1\to 0}\circ\Phi^{(A)}_{0\to 1}$ encodes $x_0^{(A)}$ into the shared Gaussian equilibrium frame via $A$'s flow and decodes it via $B$'s flow, providing a transport-based relative representation diagnostic (not an identity with algorithmic conditional complexity $K(A \mid B)$). Choosing $B = g_0$ yields a Gaussian-reference transport; its relation to $\CF$ is through the separate negentropy identity, not the transport map alone.
\end{enumerate}

\begin{table}[h]
\centering
\footnotesize
\caption{Summary of the fundamental identities coupling the forward and reverse arms of the calculus.}
\label{supp:tab:identities}
\resizebox{\textwidth}{!}{%
\begin{tabular}{@{}lll@{}}
\toprule
Identity & Mathematical statement & Structural link in the calculus \\
\midrule
Anderson reverse-time SDE & Eq.~\eqref{supp:eq:revsde} inverts Eq.~\eqref{supp:eq:forward} on laws & Forward arm $\mathcal{D}$ $\leftrightarrow$ Reverse arm $\mathcal{R}$ \\
Instantaneous change of variables & $-\log p_0(x_0) = -\log p_1(x_1) - \int_0^1 \nabla\cdot v\,\dd t$ & Probability-flow trajectory $\leftrightarrow$ Codelength $\code$ \\
Guo--Shamai--Verd\'u I--MMSE & $\rho(\gamma) = \dd I(x_0; y_\gamma)/\dd\gamma = \tfrac{1}{2}\,\mmse_p(\gamma)$ & Optimal denoising $\leftrightarrow$ Regularity spectrum \\
OU de Bruijn / Projection identity & $\frac{\dd}{\dd t}[h(p_t){-}h(g_t)] = \tfrac{\beta}{2}[J(p_t){-}J(g_t)] = \tfrac{\beta}{2}\E\|\Delta s\|^2$ & Excess entropy production $\leftrightarrow$ Score non-affinity \\
Unification identity (Thm.~\ref{supp:thm:advantage}) & $\CF = \tfrac{1}{2}\!\int_0^\infty (\mmse_g{-}\mmse_p)\,\dd\gamma = \KL{p_0}{g_0}$ & Complexity $\CF$ $\leftrightarrow$ Regularity $\rho$ $\leftrightarrow$ Codelength $\code$ \\
\bottomrule
\end{tabular}%
}
\end{table}

\section{Estimation Status, Model-Relativity, and the Downward-Bias Theorem}\label{supp:sec:estimation}

When the true score $s(x,t)$ is approximated by a learned network $s_\theta(x,t)$ (or noise predictor $\hat{\varepsilon}_\theta(x_t, \gamma) = -\sigma_t s_\theta(x_t, t)$), the plug-in Tweedie denoiser is $\hat{x}_0^\theta(x_t,t) = (x_t - \sigma_t\hat{\varepsilon}_\theta(x_t,\gamma))/\alpha_t$, with empirical denoising error $\mmse_p^{\mathrm{learned}}(\gamma) := \E\|x_0 - \hat{x}_0^\theta(x_t,t)\|^2_{\snr=\gamma}$ and learned complexity density $c^{\mathrm{learned}}(\gamma) := \frac{1}{2}[\mmse_g(\gamma) - \mmse_p^{\mathrm{learned}}(\gamma)]$. A foundational statistical property of this estimator is that approximation error biases complexity downward or leaves it unchanged:

\begin{proposition}[Suboptimal learned denoisers cannot bias $\CF^{\mathrm{learned}}$ upward in expectation]\label{supp:prop:downward_bias}
At every SNR $\gamma > 0$, let $\hat{x}_0^{\mathrm{exact}}(x_t,t) = \E[x_0 \mid x_t]$ denote the true Bayes-optimal denoiser. For any learned denoiser $\hat{x}_0^\theta(x_t,t)$,
\begin{equation}
\mmse_p^{\mathrm{learned}}(\gamma) = \mmse_p^{\mathrm{exact}}(\gamma) + \E\!\left[\big\|\hat{x}_0^{\mathrm{exact}}(x_t,t) - \hat{x}_0^\theta(x_t,t)\big\|^2\right] \ge \mmse_p^{\mathrm{exact}}(\gamma),
\end{equation}
and consequently
\begin{equation}
c^{\mathrm{learned}}(\gamma) = c^{\mathrm{exact}}(\gamma) - \tfrac{1}{2}\,\E\!\left[\big\|\hat{x}_0^{\mathrm{exact}}(x_t,t) - \hat{x}_0^\theta(x_t,t)\big\|^2\right] \le c^{\mathrm{exact}}(\gamma).
\label{supp:eq:downward_bias_supp}
\end{equation}
The inequality is strict wherever the learned denoiser differs from the Bayes-optimal denoiser on a set of positive probability. Integrating over $[\gamma_{\min}, \gamma_{\max}]$ implies $\CF^{\mathrm{learned}}[\gamma_{\min}, \gamma_{\max}] \le \CF^{\mathrm{exact}}[\gamma_{\min}, \gamma_{\max}]$ (up to finite-sample Monte Carlo variance): in population expectation with the fixed exact Gaussian reference, a suboptimal score network cannot bias this MMSE-based estimator upward (although finite-sample estimates can fluctuate upward).
\end{proposition}
\begin{proof}
Write $x_0 - \hat{x}_0^\theta = (x_0 - \hat{x}_0^{\mathrm{exact}}) + (\hat{x}_0^{\mathrm{exact}} - \hat{x}_0^\theta)$. Upon squaring and taking expectations, the cross term vanishes by the orthogonality property of conditional expectation ($\E[(x_0 - \E[x_0\mid x_t])^\top f(x_t)] = 0$ for any $x_t$-measurable function $f$), yielding the exact Pythagorean decomposition of $\mmse_p^{\mathrm{learned}}(\gamma)$. Subtracting $\frac{1}{2}\mmse_p^{\mathrm{learned}}(\gamma)$ from $\frac{1}{2}\mmse_g(\gamma)$ gives Eq.~\eqref{supp:eq:downward_bias_supp}.
\end{proof}

\section{Learned-Model Experiment: Standardized Mode-Filling Protocol and Results}\label{supp:sec:experiment}

\paragraph{Standardized mode-filling family.} To test whether the learned complexity captures the characteristic one-humped profile, we construct a family at fixed variance that progresses from a single Gaussian through intermediate multimodal structure toward effective Gaussian randomness (Gaussian baseline $\to$ multimodal structure $\to$ Gaussian randomness). A pool of $64$ raw mode means $\{m_i\}_{i=1}^{64} \stackrel{\mathrm{i.i.d.}}{\sim} \mathcal{N}(0,1)$ is drawn once with a fixed seed, with raw component standard deviation $s_{\mathrm{raw}} = 0.15$. For each $k \in \{1, 2, 3, 4, 6, 8, 12, 16, 24, 32, 48, 64\}$, the raw equal-weight mixture $\tilde{p}_0^{(k)}(\tilde{x}) = \frac{1}{k}\sum_{i=1}^k \mathcal{N}(\tilde{x}; m_i, s_{\mathrm{raw}}^2)$ has mean $\bar{m}_k = \frac{1}{k}\sum_{i=1}^k m_i$ and variance $V_k = s_{\mathrm{raw}}^2 + \frac{1}{k}\sum_{i=1}^k (m_i - \bar{m}_k)^2$. Standardizing via $x_0 = (\tilde{x} - \bar{m}_k)/\sqrt{V_k}$ yields the unit-variance mixture
\begin{equation}
p_0^{(k)}(x_0) = \frac{1}{k}\sum_{i=1}^k \mathcal{N}\!\left(x_0;\ \mu_{i,k},\ s_k^2\right),
\qquad
\mu_{i,k} = \frac{m_i - \bar{m}_k}{\sqrt{V_k}},
\qquad
s_k = \frac{s_{\mathrm{raw}}}{\sqrt{V_k}},
\end{equation}
for which $\E[x_0] = 0$, $\Sigma_0 = 1$, $\Sigma_t = \alpha_t^2 + \sigma_t^2 = 1$ for all $t$, and $\mmse_g(\gamma) = 1/(1+\gamma)$ in closed form. At $k=1$, $p_0^{(1)} = \mathcal{N}(0,1)$ ($\CF = 0$); at intermediate $k$, $p_0^{(k)}$ is strongly multimodal ($\CF > 0$); in an idealized extension with an expanding i.i.d. pool of means, the empirical measure converges to $\mathcal{N}(0,1)$ as $k\to\infty$, so the standardized mixture approaches a Gaussian and $\CF(k)\to0$. For completeness, this convergence holds in relative entropy: the empirical measure of the means converges almost surely in quadratic Wasserstein distance to $\mathcal{N}(0,1)$ (weak convergence and convergence of second moments). For any coupling of the empirical and limiting means, convexity of relative entropy bounds the divergence of their Gaussian-smoothed laws by the mean squared coupling distance divided by $2s_{\mathrm{raw}}^2$. Minimizing over couplings therefore gives convergence of the raw mixture in relative entropy to $\mathcal{N}(0,1+s_{\mathrm{raw}}^2)$. The divergence to its own moment-matched Gaussian is no larger, and affine invariance gives $\CF(k)\to0$ after standardization. The reported experiment uses only the finite pool of $64$ means.

\paragraph{Exact quadrature reference and learned pipeline.} For each $k$, the exact reference $J(p_t^{(k)})$ is computed by dense-grid numerical quadrature of the exact mixture score, converted to $\mmse_p^{\mathrm{exact}}(\gamma)$ via Lemma~\ref{supp:lem:mmsefisher}, and integrated over the declared band $[\gamma_{\min}, \gamma_{\max}] = [10^{-2}, 10^3]$ via the trapezoid rule in $u = \log\gamma$ ($\dd\gamma = \gamma\,\dd u$):
\begin{equation}
\CF[\gamma_{\min}, \gamma_{\max}] = \int_{\log  \gamma_{\min}}^{\log  \gamma_{\max}} \gamma\,c(\gamma)\,\dd(\log\gamma) \approx \sum_{j=1}^{M-1} \frac{\gamma_j c(\gamma_j) + \gamma_{j+1}c(\gamma_{j+1})}{2}\,\big(\log \gamma_{j+1} - \log \gamma_j\big),
\qquad M = 48.
\end{equation}
For the learned pipeline, a 3-layer $\tanh$ MLP ($128$ hidden units per layer) taking ($x_t$, Fourier features of normalized $\log\gamma$) predicts $\hat{\varepsilon}_\theta(x_t, \gamma)$ and is trained on $1.8\times 10^5$ pairs per $k$ ($3\times 10^4$ clean draws $\times 6$ noise realizations, $\gamma$ log-uniform on $[10^{-3}, 10^5]$, Adam optimizer, batch size $1024$, $25$ epochs, $2$--$3$ independent seeds per $k$). Evaluation uses $1.2\times 10^5$ held-out samples at each of the $M = 48$ log-spaced grid points $\gamma_j \in [10^{-2}, 10^3]$.

\paragraph{Empirical noise floor $\Phi$ and quantitative comparison.} On $k=1$ ($p_0^{(1)} = \mathcal{N}(0,1)$), Proposition~\ref{supp:prop:downward_bias} dictates that score approximation error produces a small negative value, measured at $\CF^{\mathrm{learned}}(1) = -0.026 \pm 0.001$ nats. Setting the empirical noise floor to $\Phi := |\CF^{\mathrm{learned}}(1)| = 0.026$ nats defines the empirical reference magnitude reported in Table~\ref{supp:tab:t1a_results}. Across all $12$ values of $k$, the Spearman rank correlation between exact and learned complexity is $\rho_S = 0.979$.

\begin{table}[h]
\centering
\footnotesize
\caption{Exact quadrature vs.\ learned score-model band-limited complexity $\CF[\gamma_{\min}, \gamma_{\max}]$ (in nats, over $\gamma \in [10^{-2}, 10^3]$) across the standardized mode-filling family (twelve values of $k$ from $1$ to $64$). Noise floor $\Phi = 0.026$ nats; Spearman rank correlation $\rho_S = 0.979$.}
\label{supp:tab:t1a_results}
\begin{tabular}{@{}rrrr@{}}
\toprule
Modes $k$ & Exact $\CF$ (nats) & Learned $\CF$ (mean $\pm$ s.d., nats) & Status relative to noise floor $\pm\Phi$ \\
\midrule
1  & $0.0000$ & $-0.026 \pm 0.001$ & Calibrates floor $\Phi = 0.026$ \\
2  & $0.0093$ & $-0.014 \pm 0.010$ & Within floor ($|\CF| \le \Phi$) \\
3  & $0.0265$ & $+0.005 \pm 0.012$ & Within floor ($|\CF| \le \Phi$) \\
4  & $0.1494$ & $+0.126 \pm 0.005$ & Resolved structure ($\sim 4.8\Phi$) \\
6  & $0.1028$ & $+0.084 \pm 0.007$ & Resolved structure ($\sim 3.2\Phi$) \\
8  & $0.2649$ & $+0.240 \pm 0.006$ & Peak resolved structure ($\sim 9.2\Phi$) \\
12 & $0.1435$ & $+0.116 \pm 0.000$ & Resolved structure ($\sim 4.5\Phi$) \\
16 & $0.0893$ & $+0.067 \pm 0.001$ & Resolved structure ($\sim 2.6\Phi$) \\
24 & $0.0653$ & $+0.020 \pm 0.003$ & Near floor threshold \\
32 & $0.0760$ & $+0.030 \pm 0.000$ & Resolved secondary peak ($\sim 1.2\Phi$) \\
48 & $0.0529$ & $-0.006 \pm 0.017$ & Re-Gaussianized tail ($|\CF| \le \Phi$) \\
64 & $0.0343$ & $-0.014 \pm 0.001$ & Re-Gaussianized tail ($|\CF| \le \Phi$) \\
\bottomrule
\end{tabular}
\end{table}

\end{document}